\RequirePackage{fix-cm}

\documentclass[suppldata]{interact} % Suppress the journal's compilation date.
\usepackage[numbers,sort&compress]{natbib}
\usepackage{needspace}
\usepackage[hidelinks]{hyperref}
\hypersetup{
  pdftitle={Classical field dynamics of polariton condensation: the role of dissipation},
  pdfauthor={D. A. Saltykova, A. Kudlis, A. V. Yulin, I. A. Shelykh}
}
\bibpunct[, ]{[}{]}{,}{n}{,}{,}

\newcommand{\dd}{\mathrm{d}}
\newcommand{\ii}{\mathrm{i}}
\newcommand{\e}{\mathrm{e}}
\newcommand{\br}{\mathbf r}
\newcommand{\bk}{\mathbf k}
\newcommand{\bq}{\mathbf q}

\newcommand{\LP}{\mathrm{LP}}

\begin{document}

\articletype{REVIEW ARTICLE}

\title{Classical field dynamics of polariton condensation: the role of dissipation}

\author{
\name{D.~A. Saltykova\textsuperscript{a}, A. Kudlis\textsuperscript{b}, A.~V. Yulin\textsuperscript{a}, I.~A. Shelykh\textsuperscript{b} \thanks{CONTACT I.~A. Shelykh. Email: shelykh@hi.is}}
\affil{\textsuperscript{a}ITMO University, St. Petersburg 197101, Russia; \textsuperscript{b}Science Institute, University of Iceland, Dunhagi 3, IS-107 Reykjavik, Iceland}
}

\maketitle
\vspace{-3pt}

\begin{abstract}
Exciton--polariton condensates combine coherent collective dynamics
with continuous particle exchange and dissipation. Understanding their
behaviour requires distinguishing the effects of coherent driving,
reservoir-mediated feeding, and energy and spin relaxation. In this
review, we discuss classical-field descriptions of these processes,
starting from coupled exciton and photon fields and their reduction
to effective lower-polariton Gross--Pitaevskii equations. We first consider resonantly driven polariton fluids. The external
optical field fixes the phase of the directly driven mode, and
interactions give rise to optical bistability, polarisation switching
and a modified excitation spectrum. We then
turn to non-resonant condensation, in which incoherent reservoirs
supply particles to the condensate and influence its stability and
collective excitations. Particular attention is given to the conditions
under which reservoir dynamics can be eliminated and to the emergence
of diffusive phase modes. Finally, we examine number-conserving energy
relaxation, its influence on collective excitations and spatial mode
selection, and its extension to spinor condensates. The resulting
description distinguishes the physical origins and dynamical
consequences of particle loss, energy redistribution and
polarisation relaxation.
\end{abstract}


\section{Introduction and experimental background}
\label{sec:introduction}

\begin{figure}
    \centering
\includegraphics[width=0.985\linewidth]{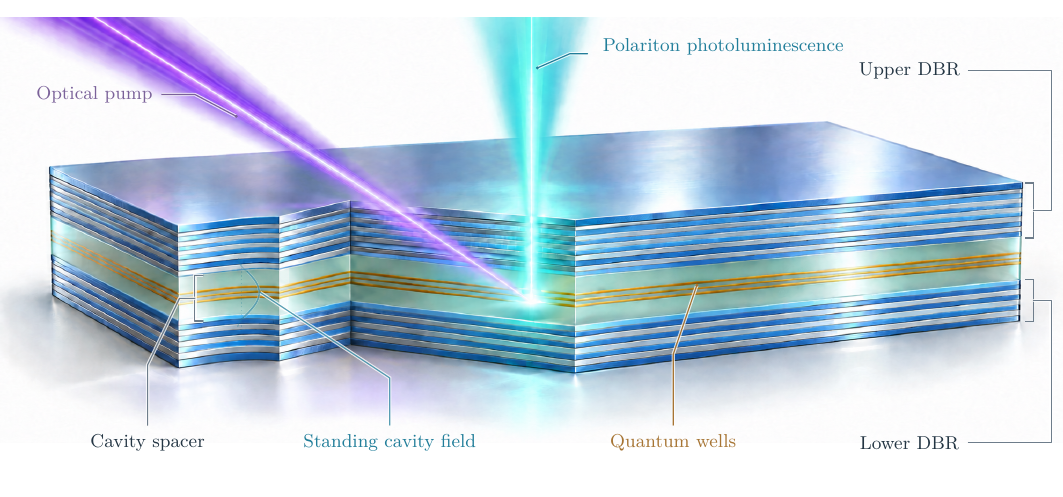}
\caption{Schematic of an optically pumped semiconductor microcavity.
Quantum wells are embedded in the cavity spacer between two distributed
Bragg reflectors (DBRs). The external pump (violet) excites the active
region, while light emitted by the polariton condensate (cyan) escapes
through the upper mirror. Layer thicknesses and beam profiles are schematic.}
\label{fig:microcavity}
\end{figure}

Exciton--polaritons arise from strong coupling between
semiconductor excitons and confined cavity photons
\citep{carusotto2013,kavokin2017}. A typical semiconductor
microcavity is illustrated in Figure~\ref{fig:microcavity}.
Owing to their hybrid light--matter nature, polaritons
combine the small effective mass inherited from the
photon component with interactions originating
predominantly from the excitonic component. Their
photonic fraction also provides direct optical access
to the polariton field through the light emitted from
the microcavity.

\begin{figure}
    \centering
\includegraphics[width=1\linewidth]{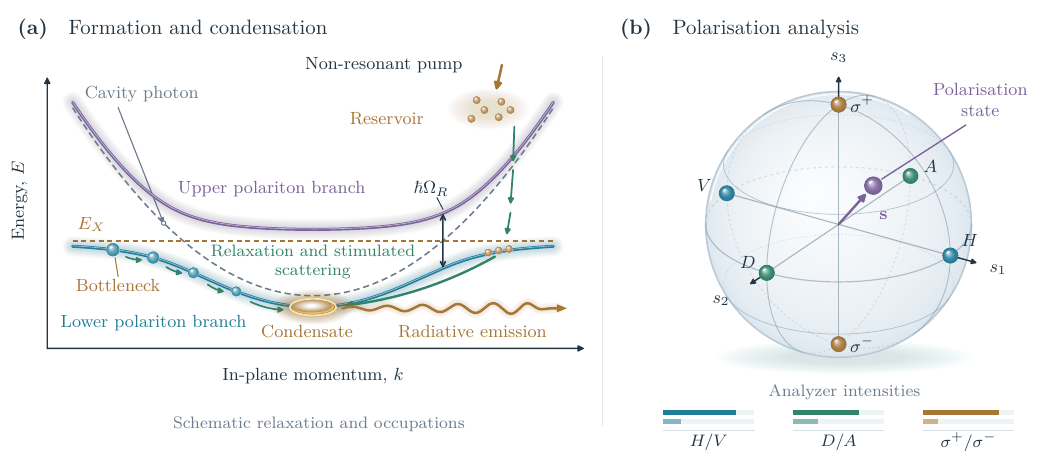}
\caption{Polariton formation, condensation, and polarisation.
(a) Calculated bare exciton and cavity-photon dispersions hybridise into lower- and upper-polariton branches. The horizontal axis shows one signed component of \(\bk\). Occupation symbols, the bottleneck, and relaxation towards the branch minimum are schematic; radiative loss provides optical access to the condensate.
(b) A fully polarised example on the Poincar\'e sphere is specified by its normalised Stokes vector. The six reference states identify the complementary linear and circular analyser pairs. Upper and lower intensity bars follow the labelled pair order. Shading and glow do not represent populations or linewidths.}
\label{fig:polariton-overview}
\end{figure}

At low densities, polaritons behave approximately as weakly interacting
bosonic quasiparticles and can form macroscopically occupied coherent states.
Under non-resonant excitation, higher-energy carriers and excitons relax
and feed low-energy polariton states through stimulated scattering,
allowing condensation \citep{imamoglu1996,deng2010,kasprzak2006}.
\Needspace{3\baselineskip}
The formation of polariton branches, relaxation towards
low-energy states and polarisation properties are
illustrated in Figure~\ref{fig:polariton-overview}.
Unlike approximately isolated atomic condensates,
polariton condensates have a finite lifetime, and
their stationary population must be maintained by
a balance between particle feeding and loss.

\subsection{From excitons and confined photons to polaritons}
\label{sec:polariton-basics}

An exciton is a Coulomb-bound state of a conduction-band electron and a
valence-band hole. In a quantum well, confinement along the growth direction
makes its low-energy centre-of-mass motion approximately two-dimensional.
In the parabolic, isotropic effective-mass approximation,
\(E_X(k)=E_X(0)+\hbar^2k^2/(2M_X)\),
where \(\bk\) is the in-plane centre-of-mass wave vector,
\(k=|\bk|\), and \(M_X=m_e^*+m_h^*\) is the sum of the in-plane
electron and hole effective masses. For anisotropic bands, the scalar
effective mass is replaced by an in-plane mass tensor.

A Wannier--Mott exciton is composite, but in a dilute quasi-two-dimensional
gas satisfying the condition \(n_X a_B^2\ll1\), where \(n_X\) is the areal exciton density
and \(a_B\) is the effective exciton Bohr radius, the overlap of distinct
excitons and the associated Pauli-exchange corrections are small.
An effective bosonic description is therefore valid to leading order
\citep{combescot2008,kavokin2017}.

A planar microcavity supplies the photonic component. A pair of Bragg mirrors
quantises the longitudinal motion while leaving the in-plane motion
free. Around $k=0$, the cavity-photon dispersion is
parabolic,
\(E_{\rm cav}(k)\simeq E_{\rm cav}(0)+\hbar^2k^2/(2m_{\rm cav})\), with an
in-plane effective mass typically \(10^{-5}\)--\(10^{-4}\) of the
free-electron mass \citep{savona1999,carusotto2013}. The two effective masses have different origins: electronic band curvature
for the exciton and optical confinement for the cavity photon.

\Needspace{11\baselineskip}
When the two bare modes are tuned close to resonance, coherent light--matter
coupling hybridises them. In the simplest linear and lossless description within the rotating-wave approximation, one can describe the dispersions of non-interacting polaritons using a simple Hamiltonian of two coupled modes, corresponding to excitons and cavity photons:
\begin{equation}
H_{\bk}=
\begin{pmatrix}
E_{\rm cav}(k) & \hbar\Omega_R/2\\
\hbar\Omega_R/2 & E_X(k)
\end{pmatrix},
\label{eq:polariton-coupling}
\end{equation}
where \(\hbar\Omega_R\) is the resonant Rabi splitting. Its diagonalisation gives
the lower- and upper-polariton branches; their resolved anticrossing identifies the strong-coupling
regime \citep{weisbuch1992,savona1999,carusotto2013}.

A lower-polariton state, which will be the focus of our further discussion, can be written as
\(|\LP,\bk\rangle=C_k|{\rm cav},\bk\rangle+X_k|X,\bk\rangle\), where $C_k$ and $X_k$ are the photonic and excitonic amplitudes, also known as Hopfield coefficients, which satisfy the condition
\(|C_k|^2+|X_k|^2=1\) \citep{hopfield1958,kavokin2017}. The photonic weight
largely controls the mass, radiative decay and optical readout, whereas the
excitonic weight controls the dominant interaction nonlinearity. Mirror
leakage both limits the lifetime and provides a probe: the
far-field emission angle maps the in-plane momentum, interferometry measures
first-order coherence, and polarisation-resolved detection reveals the
emitted polarisation state \citep{deng2010,carusotto2013}.

For the optically bright heavy-hole exciton doublet considered here, the
angular-momentum projections \(J_z=\pm1\) couple to the corresponding
circular photon polarisations. Retaining both polarisations therefore gives
two lower- and two upper-polariton modes. In the absence of polarisation
splittings, each branch is doubly degenerate \citep{shelykh2010review}. This selection rule
sets the four-component field description introduced in
Section~\ref{sec:four-field-model}.

\subsection{Experimental evidence for polariton condensation}
\label{sec:experimental-condensation}

\emph{Polariton condensation} denotes macroscopic occupation of one
lower-polariton state, or a coherent superposition of a small number of such
states, accompanied by the spontaneous emergence of phase coherence under
non-resonant excitation. Identifying the coherent emission as polariton condensation
requires evidence that strong light--matter coupling persists
above threshold \citep{deng2003lasing,bajoni2007,deng2010}. 
Polariton condensation should be distinguished from the formation of a
macroscopically occupied state under resonant pumping. For example, resonant
pumping near the inflection point of the lower branch can be accompanied by
stimulated parametric amplification and population redistribution, with
simultaneous feeding of the signal and idler states \citep{savvidis2000,stevenson2000,baumberg2000,baas2006,ciuti2000amplifier,ciuti2001luminescence,whittaker2001parametric,carusotto2005coherence}. 

Under non-resonant excitation, stimulated polariton photoluminescence and
low-energy accumulation were reported
\citep{dang1998,deng2002,richard2005}. Spectroscopic imaging revealed
enhanced spatial and angular coherence at the stimulation onset \citep{richard2005prl}. Kasprzak et al.\ then observed
macroscopic low-momentum occupation together with long-range spatial
coherence while strong coupling persisted \citep{kasprzak2006}. Subsequent
experiments established extended spatial coherence
\citep{deng2007spatial}, condensation in a harmonic trap
\citep{balili2007}, and suppression of zero-delay bunching, with
\(g^{(2)}(0)\) approaching the coherent-state value near threshold
\citep{kasprzak2008g2}.

Threshold behaviour, linewidth narrowing and a low-energy emission peak
can also accompany weak-coupling photon lasing \citep{bajoni2007}. Identifying
polariton condensation therefore requires these observations to be combined
with coherence measurements and evidence that strong coupling survives the
threshold \citep{deng2003lasing,keeling2007review,deng2010,carusotto2013}.
At higher carrier densities, screening, phase-space filling and dephasing
can destroy strong coupling and lead to photon lasing
\citep{deng2010,carusotto2013}.

Excitation spectroscopy probes the interactions within the occupied state.
Measurements in long-lived condensates resolve the crossover from a
parabolic to a sound-like dispersion \citep{ballarini2020directional};
quantum-depletion and Bogoliubov-spectroscopy studies distinguish normal
and ghost branches and their reservoir-dependent weights
\citep{pieczarka2020observation,pieczarka2022bogoliubov}. These are
particle--hole partners, whereas lower and upper polaritons are the modes
of exciton--photon hybridisation. The collective spectrum probes interactions and reservoir response,
whereas the separation, linewidths and optical weights of the lower- and
upper-polariton resonances assess the persistence of strong coupling
\citep{carusotto2013}.

\subsection{Different platforms supporting polariton condensation}
\label{sec:different_platforms}

Early experiments established condensation in CdTe/CdMgTe quantum-well
microcavities \citep{kasprzak2006,kasprzak2008g2} and room-temperature
polariton lasing in bulk GaN microcavities \citep{Christopoulos2007}.
Subsequent work extended the available materials and confinement geometries.
Condensation involving monolayer \(\mathrm{MoSe_2}\) excitons was observed
in a hybrid \(\mathrm{MoSe_2}\)--GaAs structure \citep{waldherr2018};
a monolayer-\(\mathrm{WS_2}\) cavity exhibited room-temperature macroscopic
ground-state occupation and temporal coherence \citep{zhao2021}.
A lead-halide perovskite lattice also supported room-temperature condensation,
in this case in excited \(p_y\)-orbital states with long-range spatial
coherence \citep{su2020}.

Perovskite devices also allow electrical control. In a liquid-crystal
cavity containing a \(\mathrm{CsPbBr_3}\) microplate, voltage changes the
liquid-crystal orientation. Together with the perovskite anisotropy and a
built-in potential gradient, this controls vortex formation and handedness
at room temperature \citep{zhai2023electrically}. Electrical injection has
been achieved separately in a perovskite polariton laser diode under direct
current at cryogenic temperature \citep{pushkarev2026diode}. In a perovskite
metasurface, spatially profiled non-resonant pumping and interactions create
an effective complex potential for Dirac-like polaritons. The observed
energy quantisation and multimode condensation show how gain and loss can
confine occupied states within a gapless dispersion
\citep{masharin2026dirac}.

Magnetic semiconductors provide an additional degree of control. In CrSBr,
experiments have established magnetically tunable strong or ultrastrong
coupling and a pronounced interplay of material and photonic anisotropies
\citep{wang2023crsbr,li2024crsbr}. Han et al.\ reported condensate
coherence and a nonlinearity sensitive to magnetic order in a preprint
\citep{han2025crsbr}. Zhang et al.\ shifted the condensate energy by up to 10.5~meV in a 2~T field. Increasing the optical pump through threshold produced spectral narrowing and enhanced
spatial and temporal coherence \citep{zhang2025crsbr}. Strong magnetic
control of the coupling strength and nonlinear optical response has also
been demonstrated in a further CrSBr cavity platform \citep{li2026crsbr}.

Raman-assisted condensation has also been proposed for hybrid
Raman-phonon--cavity-photon modes \citep{bourzutschky2024raman}, although
these are distinct from the exciton--polaritons considered below. Across
exciton--polariton platforms, the relevant lifetimes, nonlinearities and
polarisation splittings vary substantially, making it important to state
the approximations behind each effective model.

\subsection{Experimental polarisation and spin signatures}
\label{sec:experimental-polarisation}

The bright exciton doublet allows the polariton pseudospin to be studied
through the polarisation of the emitted light \citep{shelykh2010review}.
The normalised Stokes parameters are
\begin{equation}
\begin{aligned}
s_1&=\frac{I_H-I_V}{I_H+I_V},
&
s_2&=\frac{I_D-I_A}{I_D+I_A},
&
s_3&=\frac{I_{\sigma^+}-I_{\sigma^-}}
          {I_{\sigma^+}+I_{\sigma^-}}.
\end{aligned}
\label{eq:experimental-stokes}
\end{equation}
Here \(H,V\) denote horizontal and vertical linear polarisations,
while \(D,A\) denote linear polarisations at \(+45^\circ\) and
\(-45^\circ\) relative to \(H\); \(\sigma^\pm\) are the circular channels.
The degree of linear polarisation is
\(P_{\rm L}=\sqrt{s_1^2+s_2^2}\).
For \(P_{\rm L}>0\), its orientation is
\(\theta_{\rm L}=\tfrac12\arg(s_1+\ii s_2)\), defined modulo \(\pi\).
The parameter \(s_3\) measures the circular-polarisation imbalance;
its sign depends on the adopted \(\sigma^\pm\) convention.
The relation of these Stokes parameters to the coherent spinor field is given in
Section~\ref{sec:polarisation-multistability}.

Experiments reveal both pinned and spontaneously selected states. In a
non-resonantly pumped CdTe microcavity, the linear-polarisation degree rises
sharply above threshold while its direction remains pinned to a
crystallographic axis \citep{kasprzak2007pol}. Under pulsed excitation
of a room-temperature GaN polariton laser, single-shot measurements
revealed substantial polarisation, but its Stokes-vector direction varied
randomly between pulses.
The ensemble-averaged Stokes vector is consistent with zero,
although the mean single-shot polarisation degree is finite
\citep{baumberg2008}. Optically trapped condensates can also bifurcate
spontaneously into two elliptically polarised states of opposite handedness
\citep{ohadi2015}. Polarisation is therefore a dynamical variable, rather than a fixed
attribute of the occupied mode. Its orientation can be pinned by anisotropy,
selected spontaneously or changed by spin-dependent gain, loss and
interactions.

\subsection{Polariton condensates versus their atomic counterparts}
\label{sec:comparison_with_atomic_BEC}

Macroscopic occupation, phase coherence and interaction-induced collective
motion connect polariton condensation to Bose--Einstein condensation in
ultracold atomic gases \citep{deng2010,carusotto2013}. The comparison is
useful for both the spatial flow and the internal spin dynamics.

In atomic spinor condensates, magnetic sublevels of a hyperfine manifold
form a multicomponent order parameter. For spin-1 atoms, spin-dependent
collisions can convert two atoms with \(m_F=0\) into a pair with
\(m_F=+1\) and \(m_F=-1\), and vice versa. These collisions produce
coherent spin-mixing oscillations while conserving atom number and
longitudinal magnetisation in the absence of spin-nonconserving processes
\citep{chang2005spinor,stamperkurn2013spinor}. Atomic hyperfine spin and
polariton polarisation pseudospin have different microscopic origins,
but both admit coherent dynamics between internal components.

Both systems also support quantised vortices. Their observation in
polariton condensates \citep{lagoudakis2008} shows that the phase can wind
around a density core despite particle loss. Spatially inhomogeneous
pumping and decay can themselves sustain rotating vortex arrays without
rotation of the trap \citep{keeling2008vortices}. A ground mode competing
with a vortex mode will provide the example of energy relaxation in
Section~\ref{sec:ground-mode-selection}.

The shorter polariton lifetime makes pumping essential for maintaining a
stationary state. Non-resonant feeding also introduces a reservoir response
time, while resonant driving fixes the frequency and phase of the directly
pumped field. These differences determine which atomic-condensate ideas can
be carried over and which require an open-system description.

We use conservative Gross--Pitaevskii theory as a reference, then introduce
the coupled exciton and photon fields. Restricting the polarisation and
projecting onto the lower branch give the driven scalar and spinor models.
For non-resonant condensation we add reservoir populations and examine their
successive elimination. The final two sections treat energy and spin
relaxation that conserve particle number, separating these processes from
feeding and decay.

\section{Gross--Pitaevskii theory of ultracold atomic condensates}
\label{sec:equilibrium-gpe}

An approximately closed atomic gas provides the reference needed to
identify the effects of polariton pumping and loss. We consider a dilute,
weakly depleted gas in a static trap on time scales over which particle loss
and exchange with a thermal cloud can be neglected. The resulting
conservative field theory preserves both particle number and energy.

For the unfragmented condensates considered here, Bose--Einstein condensation
is characterised by a macroscopic eigenvalue \(N_0\) of the one-body density
matrix
\(\rho^{(1)}(\br,\br';t)=
\langle\hat\psi^\dagger(\br',t)\hat\psi(\br,t)\rangle\)
\citep{penrose1956}. Here \(\hat\psi(\br,t)\) is the bosonic annihilation-field
operator. In the usual mean-field approximation, the associated
mode is represented by the macroscopic wave function, which represents an order parameter of the system and is defined as
\begin{equation}
\psi(\br,t)=\langle\hat\psi(\br,t)\rangle
=\sqrt{n(\br,t)}\,\e^{\ii\theta(\br,t)},
\qquad
\int |\psi|^2\,\dd^3r=N_0.
\label{eq:atomic-order-parameter}
\end{equation}
Here \(n\) and \(\theta\) are the condensate density and phase.
In an exact fixed-number state, \(\langle\hat\psi\rangle=0\).

Within the low-energy sector, where only \(s\)-wave interatomic scattering is relevant, the
interatomic potential may be replaced by a contact interaction. The effective
many-body Hamiltonian is
\begin{equation}
\hat H=\int\dd^3\br\,\left[
\hat\psi^\dagger
\left(
-\frac{\hbar^2\nabla^2}{2m}
+V_{\rm ext}(\br)
\right)\hat\psi
+\frac{g}{2}\hat\psi^\dagger\hat\psi^\dagger\hat\psi\hat\psi
\right],
\qquad
g=\frac{4\pi\hbar^2a_s}{m},
\label{eq:atomic-hamiltonian}
\end{equation}
where \(m\) is the atomic mass, \(V_{\rm ext}(\br)\) is the external
trapping potential, and \(a_s\) is the three-dimensional \(s\)-wave
scattering length. For a dilute, weakly depleted gas, the gas parameter
satisfies \(n_{\rm 3D}|a_s|^3\ll1\), where \(n_{\rm 3D}\) is a characteristic
three-dimensional atomic density. Taking the expectation value of the
Heisenberg equation and applying the mean-field closure
\(\langle\hat\psi^\dagger\hat\psi\hat\psi\rangle
\simeq|\psi|^2\psi\) gives
\begin{equation}
\ii\hbar\partial_t\psi=
\left[
-\frac{\hbar^2\nabla^2}{2m}
+V_{\rm ext}(\br)
+g|\psi|^2
\right]\psi,
\label{eq:atomic-gpe}
\end{equation}
the time-dependent Gross--Pitaevskii equation
\citep{gross1961,pitaevskii1961}. For a real, time-independent potential and vanishing boundary fluxes,
Equation~\eqref{eq:atomic-gpe} conserves the total number of particles within the condensate together with the Gross--Pitaevskii energy functional
\citep{dalfovo1999,PitaevskiiBook},
\[
E[\psi]=\int\dd^3r\,
\left[
\frac{\hbar^2}{2m}|\nabla\psi|^2
+V_{\rm ext}(\br)|\psi|^2
+\frac{g}{2}|\psi|^4
\right].
\]

\begin{figure}
    \centering
    \includegraphics[width=1\linewidth]{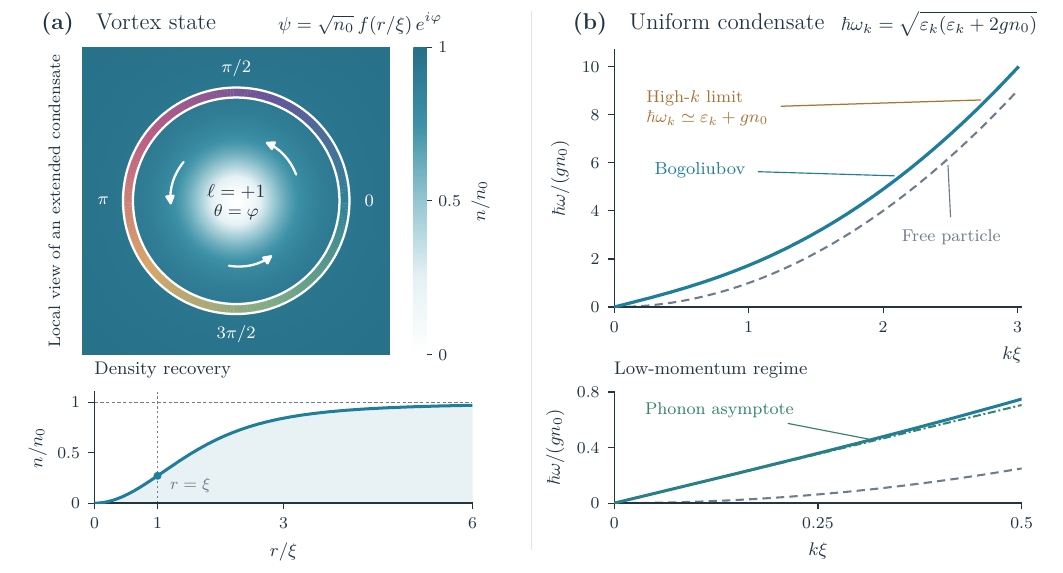}
    \caption{Conservative Gross--Pitaevskii theory.
    (a) Calculated density map and radial profile of a stationary singly
    quantised vortex in an extended condensate. Blue shading represents
    density, the coloured ring shows phase winding, and white arrows
    indicate circulation. The square is a local field of view rather
    than a cloud boundary. The marked healing length characterises
    density recovery without defining a sharp vortex-core edge.
    (b) Bogoliubov spectrum of a uniform, vortex-free condensate at rest
    (solid blue), compared with the free-particle dispersion (grey dashed).
    The gold annotation indicates the high-momentum limit; the separate
    lower plot resolves the low-momentum regime and includes the phonon
    asymptote (green dash-dotted). Panels (a) and (b) describe different
    background states.}
    \label{fig:conservative-gpe}
\end{figure}

For a homogeneous repulsive gas, \(V_{\rm ext}=0\) and \(g>0\), the
stationary solution is
\[
\psi_0(\br,t)
=
\sqrt{n_0}\,\e^{-\ii\mu t/\hbar},
\qquad
\mu=gn_0,
\]
where \(n_0\) is the uniform condensate density and \(\mu\) is the chemical
potential. To obtain the spectrum of small-amplitude excitations, we
linearise Equation~\eqref{eq:atomic-gpe} about this state by writing
\[
\psi(\br,t)
=
\e^{-\ii\mu t/\hbar}
\left[
\sqrt{n_0}
+
u_{\bk}\e^{\ii(\bk\cdot\br-\omega t)}
+
v_{\bk}^*\e^{-\ii(\bk\cdot\br-\omega t)}
\right],
\]
with \(|u_{\bk}|,|v_{\bk}|\ll\sqrt{n_0}\).
Retaining only terms linear in \(u_{\bk}\) and \(v_{\bk}\)
gives the Bogoliubov--de Gennes eigenvalue problem
\begin{equation}
\hbar\omega
\begin{pmatrix}
u_{\bk}\\[1mm]
v_{\bk}
\end{pmatrix}
=
\begin{pmatrix}
\varepsilon_k+gn_0 & gn_0\\
-gn_0 & -(\varepsilon_k+gn_0)
\end{pmatrix}
\begin{pmatrix}
u_{\bk}\\[1mm]
v_{\bk}
\end{pmatrix},
\qquad
\varepsilon_k=\frac{\hbar^2k^2}{2m}.
\label{eq:atomic-bdg-matrix}
\end{equation}
The characteristic equation gives two eigenfrequencies of opposite
signs. The positive-frequency branch is
\begin{equation}
\hbar\omega_k
=
\sqrt{\varepsilon_k\left(\varepsilon_k+2gn_0\right)}.
\label{eq:atomic-bogoliubov-spectrum}
\end{equation}
At \(k\xi\ll1\), with healing length
\(\xi=\hbar/\sqrt{2mgn_0}\), this branch is phonon-like,
\(\omega_k\simeq c_s k\), where \(c_s=\sqrt{gn_0/m}\);
at \(k\xi\gg1\), it approaches
\(\hbar\omega_k\simeq\varepsilon_k+gn_0\)
\citep{bogoliubov1947}. Sound propagation and Bragg spectroscopy have
confirmed these regimes in atomic condensates
\citep{andrews1997,andrews1998erratum,steinhauer2002}.
The Bogoliubov dispersion, including its low-momentum phonon regime,
is illustrated in Figure~\ref{fig:conservative-gpe}(b).

Interactions therefore replace the quadratic low-energy spectrum
by a gapless sound branch. Applied to this Bogoliubov branch, the
Landau criterion gives \(v_{\rm L}=\inf_{k>0}[\omega_k/k]=c_s\),
whereas the ideal-gas spectrum gives zero.
Moving-obstacle experiments have demonstrated a finite threshold
for dissipation, although vortex nucleation and spatial
inhomogeneity can reduce the observed critical velocity below
\(c_s\) \citep{landau1941,raman1999,dalfovo1999}.

The same equation also admits vortex states, which will enter the mode
competition discussed in Section~\ref{sec:ground-mode-selection}. Unlike a
Bogoliubov perturbation of a uniform condensate, a vortex is a nonlinear
state with nonuniform density and phase. Around an isolated core, a closed
contour \(C\) on which the field is nonzero obeys
\[
\oint_C\nabla\theta\cdot\dd\mathbf l=2\pi\ell,
\qquad \ell\in\mathbb Z,
\]
because the complex field is single-valued. The integer \(\ell\) is the
winding number. In three dimensions a straight core is a line of vanishing
density; a transverse cross-section intersects that line at a point.
For an otherwise uniform untrapped condensate, a vortex along the \(z\)
axis has the stationary form
\begin{equation}
\psi_\ell(r,\varphi,t)=
\sqrt{n_0}\,f_\ell(r)
\e^{\ii\ell\varphi-\ii\mu t/\hbar},
\qquad
\mathbf v_s=\frac{\hbar}{m}\nabla\theta,
\qquad
\oint_C\mathbf v_s\cdot\dd\mathbf l
=\ell\frac{h}{m}.
\label{eq:atomic-vortex}
\end{equation}
The stationary Gross--Pitaevskii equation determines the radial profile
\(f_\ell\), with \(f_\ell(0)=0\) for \(\ell\ne0\) and
\(f_\ell\to1\) far from the core. A singly quantised vortex has
\(|\ell|=1\) and one quantum of circulation in either direction. Its
core scale is the healing length \(\xi\); multiply quantised vortices
in the same homogeneous model have a larger depleted region because of
the stronger centrifugal term. Atomic vortex observations are reported
in Refs.~\citep{matthews1999,madison2000}, and
Figure~\ref{fig:conservative-gpe}(a) shows the density and phase of a
singly quantised vortex. Its own excitation spectrum would require
linearisation about this nonuniform background, rather than the uniform
state used in Equation~\eqref{eq:atomic-bdg-matrix}.

The kinetic and interaction terms of this conservative theory also enter
polariton models. We next add radiative decay and a coherent optical source
to determine how an externally maintained field differs from a closed
condensate.

\section{Coherently driven--dissipative polariton fluids}
\label{sec:coherent-drive}

\subsection{Coupled exciton--photon fields and polarisation}
\label{sec:four-field-model}

A resonant laser drives the photonic part of the polariton, while
interactions act mainly through the excitonic part. Retaining both fields
therefore provides the starting point for deciding when a polariton-only
model is sufficient. We select one longitudinal cavity resonance and assume
that variations in the cavity plane are slow enough for its profile across
the cavity to remain approximately fixed. The Bragg mirrors provide
confinement; their finite transmission contributes to the photon decay
rate \citep{carusotto2013}.

For this resonance, write the positive-frequency optical field, up to its
normalisation, as
\[
\mathbf E^{(+)}(\br,z,t)\propto f(z)
\left[\mathbf e_+\psi_{C,+}(\br,t)
+\mathbf e_-\psi_{C,-}(\br,t)\right],
\qquad
\mathbf e_\pm=(\mathbf e_x\pm\ii\mathbf e_y)/\sqrt2.
\]
Here \(\br\) is the in-plane position and \(f(z)\) is the longitudinal
mode profile. The exciton amplitudes \(\psi_{X,\pm}\) describe the two
bright states coupled to these photon components. No temporal carrier has
been factored out in the equations below: \(E_{\rm cav}\), \(E_X\) and
\(\hbar\omega_{\rm p}\) use the same energy reference. In a rotating
frame, the same reference energy must be subtracted from both bare
dispersions and the pump energy.

The resulting four-field mean-field model is
\citep{carusotto2013,shelykh2010review}
\begin{subequations}
\label{eq:four-field-exciton-photon}
\begin{align}
\ii\hbar\partial_t\psi_{C,\pm}
={}&\left[E_{\rm cav}(-\ii\nabla)+V_C
\pm\frac{Z_C}{2}-\frac{\ii\hbar\kappa_C}{2}\right]\psi_{C,\pm}
+\frac{\hbar\Omega_R}{2}\psi_{X,\pm}\notag\\
&+\widehat K_{C,\pm}\psi_{C,\mp}
+F_{C,\pm}(\br)\e^{\ii(\bk_{\rm p}\cdot\br-\omega_{\rm p}t)},\\
\ii\hbar\partial_t\psi_{X,\pm}
={}&\left[E_X(-\ii\nabla)+V_X\pm\frac{Z_X}{2}
+g_{X,1}|\psi_{X,\pm}|^2+g_{X,2}|\psi_{X,\mp}|^2
-\frac{\ii\hbar\kappa_X}{2}\right]\psi_{X,\pm}\notag\\
&+\frac{\hbar\Omega_R}{2}\psi_{C,\pm}
+\widehat K_{X,\pm}\psi_{X,\mp}.
\end{align}
\end{subequations}
The rates \(\kappa_C,\kappa_X\) describe population decay.
We take \(V_C,V_X\) to be real energy shifts relative to the specified
bare dispersions and \(Z_C,Z_X\) to be real circular-polarisation
splittings. A magnetic field can tune the excitonic splitting. In this
convention, decay enters through the imaginary terms proportional to
\(\kappa_C,\kappa_X\). Polarisation-dependent lifetimes can be included
through a matrix-valued damping term, but are omitted here.

The interaction constants \(g_{X,1},g_{X,2}\) describe
co-circular and counter-circular excitons. They are taken to be real in
this model, which neglects nonlinear absorption and exciton saturation.
The coherent source acts on the photon field, while the Rabi coupling
transfers amplitude between photons and excitons of the same polarisation.
The exciton amplitude describes the coherent material polarisation;
incoherent exciton populations require additional dynamical variables.

For aligned principal anisotropy axes, a useful form of the polarisation
couplings is
\begin{equation}
\widehat K_{C,\pm}=\frac{\delta_C}{2}
+\beta_C(\hat k_x\mp\ii\hat k_y)^2,
\qquad
\widehat K_{X,\pm}=\frac{\delta_X}{2},
\qquad \hat k_j=-\ii\partial_j.
\label{eq:bare-polarisation-couplings}
\end{equation}
The real \(\delta_C,\delta_X\) describe fixed linear-polarisation
splittings. The cavity transverse-electric--transverse-magnetic (TE--TM)
splitting is represented by the real coefficient \(\beta_C\), with units
of energy times length squared. For a plane wave its off-diagonal matrix
elements are \(\beta_C k^2\e^{\mp2\ii\varphi_{\bk}}\), where
\(\varphi_{\bk}\) is the propagation angle. Momentum-dependent excitonic
polarisation mixing is neglected in Equation~\eqref{eq:bare-polarisation-couplings}.
The constant terms split the two linear polarisations at zero momentum.
Without this fixed anisotropy, the TE--TM energy splitting has magnitude
\(2|\beta_C|k^2\), while its linear eigenpolarisations rotate with the
propagation direction.

\subsection{Scalar restriction and lower-polariton projection}
\label{sec:lower-polariton-projection}

A scalar model is sufficient when excitation and evolution preserve a
single fixed polarisation. This requires more than preparing the initial
field: the pump, linear couplings and nonlinear terms must all preserve
the form

\[
\begin{pmatrix}
\psi_{C,+}\\
\psi_{C,-}
\end{pmatrix}
=\boldsymbol\chi\,\psi_C,
\qquad
\begin{pmatrix}
\psi_{X,+}\\
\psi_{X,-}
\end{pmatrix}
=\boldsymbol\chi\,\psi_X,
\qquad
\boldsymbol\chi^\dagger\boldsymbol\chi=1,
\]
where \(\boldsymbol\chi\) is independent of position and time.
For a circular state, setting
\(\widehat K_{C,\pm}=\widehat K_{X,\pm}=0\) and pumping only the
\(+\) component leaves initially absent \(-\) amplitudes equal to
zero. Diagonal circular splittings and unequal co- and counter-circular
interactions do not generate the missing component and need not vanish.

Linearly polarised states provide another example.
In the absence of circular splittings and
momentum-dependent polarisation mixing, the constant
linear anisotropies select two orthogonal linear
eigenpolarisations. For aligned principal axes, these
states can be represented by
\[
\boldsymbol\chi_\sigma=
\frac{1}{\sqrt{2}}
\begin{pmatrix}
1\\
\sigma
\end{pmatrix},
\qquad \sigma=\pm1.
\]
If both initial fields and the pump have one of these polarisations,
the equations preserve it. The linear splittings then enter only through
the eigenenergy of the selected mode.

A large energy separation between polarisation modes provides an
approximate reduction when the pump predominantly excites one of them.
For the two-field form below, the selected photon and exciton
polarisations must also be approximately the same, so that the Rabi
coupling preserves them to the retained order. The orthogonal polarisation
must remain off resonance throughout the occupied range, with residual
mixing, nonlinear shifts and linewidths small compared with its separation
from the driven mode. Under these conditions, or for either exact
fixed-polarisation restriction above, the four-field model reduces to
\begin{subequations}
\label{eq:coherent-exciton-photon-model}
\begin{align}
\ii\hbar\partial_t\psi_C
&=\left[E_{\rm cav}(-\ii\nabla)+V_C
-\frac{\ii\hbar\kappa_C}{2}\right]\psi_C
+\frac{\hbar\Omega_R}{2}\psi_X
+F_C(\br)\e^{\ii(\bk_{\rm p}\cdot\br-\omega_{\rm p}t)},\\
\ii\hbar\partial_t\psi_X
&=\left[E_X(-\ii\nabla)+V_X+g_X|\psi_X|^2
-\frac{\ii\hbar\kappa_X}{2}\right]\psi_X
+\frac{\hbar\Omega_R}{2}\psi_C.
\end{align}
\end{subequations}

The bare energies now include the shifts of the selected polarisation.
The scalar interaction is \(g_X=g_{X,1}\) for a circular state and
\(g_X=(g_{X,1}+g_{X,2})/2\) for either linear state above. These two
fields still resolve both polariton branches. An exact fixed-polarisation
restriction gives solutions of the full equations, but does not establish
their stability against fluctuations of the omitted polarisation.

The large exciton mass often permits neglecting its kinetic energy,
\(\hbar^2 k^2/(2M_X)\). This approximation requires care for narrow
spatial structures. In the intrinsic-bistability regime, the
infinite-mass equations admit discontinuities of the excitonic amplitude,
whereas a finite mass resolves the short spatial scale
\citep{yulin2015dark}. Keeping both coherent fields also gives access to
nonlinear waves involving the full light--matter dispersion; bright and
dark soliton families have been analysed in a related conservative
strong-coupling waveguide model \citep{yulin2022bright}.

Eliminating the upper branch is a separate approximation. To keep both
polarisations while making this reduction, we return to
Equation~\eqref{eq:four-field-exciton-photon}. Let \(\Delta_{\rm LU}\)
be the lower--upper separation in the occupied range. The relevant kinetic
energies, nonlinear shifts, polarisation splittings and linewidths must
be small compared with this separation. For coherent driving, we also
assume near-resonant excitation of the lower branch,
\(|\hbar\omega_{\rm p}-E_{\LP}(k_{\rm p})|\ll\Delta_{\rm LU}\), with
negligible upper-branch occupation on the time scales considered.
Potential-induced interbranch mixing must also be weak.
For reference Hopfield coefficients \(C_0,X_0\), the scalar potentials
produce an interbranch matrix element of magnitude
\begin{equation}
|V_{\rm LU}(\br)|=|C_0X_0|\,|V_C(\br)-V_X(\br)|
\ll\Delta_{\rm LU}.
\label{eq:potential-induced-branch-mixing}
\end{equation}
We further assume that the spatial variation of the exciton--photon
detuning and the occupied momentum range are sufficiently small for
\(C_0,X_0\) to be treated as constants. The coherent fields then satisfy
\begin{equation}
\psi_{C,\pm}\simeq C_0\Psi_\pm,\qquad
\psi_{X,\pm}\simeq X_0\Psi_\pm,\qquad
|C_0|^2+|X_0|^2=1.
\label{eq:lower-polariton-projection}
\end{equation}
The resulting two-component lower-polariton equation is
\begin{equation}
\begin{aligned}
\ii\hbar\partial_t\Psi_\pm
={}&\left[E_{\LP}(-\ii\nabla)+V
\pm\frac{\Delta_Z^{(E)}}2
+\alpha_1|\Psi_\pm|^2+\alpha_2|\Psi_\mp|^2
-\frac{\ii\hbar\gamma_{\LP}}2\right]\Psi_\pm\\
&+\widehat K_\pm\Psi_\mp
+F_\pm(\br)\e^{\ii(\bk_{\rm p}\cdot\br-\omega_{\rm p}t)},
\end{aligned}
\label{eq:general-lower-polariton-spinor}
\end{equation}
where, to this order in the branch projection,
\begin{equation}
\begin{aligned}
\alpha_j&=|X_0|^4g_{X,j},&
\gamma_{\LP}&=|C_0|^2\kappa_C+|X_0|^2\kappa_X,\\
V&=|C_0|^2V_C+|X_0|^2V_X,&
F_\pm&=C_0^*F_{C,\pm},\\
\Delta_Z^{(E)}&=|C_0|^2Z_C+|X_0|^2Z_X,&
\delta_{\rm l}&=|C_0|^2\delta_C+|X_0|^2\delta_X,\\
\widehat K_\pm&=\frac{\delta_{\rm l}}2
+\beta_{\rm LT}(\hat k_x\mp\ii\hat k_y)^2,&
\beta_{\rm LT}&=|C_0|^2\beta_C.
\end{aligned}
\label{eq:projected-polariton-coefficients}
\end{equation}
The decay rates are assumed spin independent. Close to the branch minimum,
\(E_{\LP}(k)\simeq E_{\LP}(0)+\hbar^2k^2/(2m_{\LP})\), with
\(m_{\LP}^{-1}\simeq |C_0|^2/m_{\rm cav}+|X_0|^2/M_X\).
Equations~\eqref{eq:general-lower-polariton-spinor} and
\eqref{eq:projected-polariton-coefficients} describe two coupled nonlinear
Schr\"odinger equations with coherent forcing and loss. With the forcing
and loss removed, they reduce to the conservative spinor
Gross--Pitaevskii equation.

The same fixed-polarisation restrictions give a scalar lower-polariton
field. Its interaction coefficient is \(g_{\LP}=\alpha_1\) for a
circular state and \(g_{\LP}=(\alpha_1+\alpha_2)/2\) for a linear
state with equal circular populations. A generic fixed elliptic spinor
is not preserved when \(\alpha_1\ne\alpha_2\). After projecting the
pump onto the selected polarisation and including its constant energy
shift in the bare dispersion, we obtain

\begin{equation}
\ii\hbar\partial_t\Psi=
\left[
E_{\LP}(-\ii\nabla)+V(\br)+g_{\LP}|\Psi|^2
-\frac{\ii\hbar\gamma_{\LP}}{2}
\right]\Psi
+
F_{\rm p}(\br)\,
\e^{\ii(\bk_{\rm p}\cdot\br-\omega_{\rm p}t)}.
\label{eq:resonant-scalar-gpe}
\end{equation}

The normalisation makes \(|\Psi|^2\) the areal polariton density.
Here \(V\) is an external or disorder potential, and we consider a
repulsive interaction \(g_{\LP}>0\). The population-decay rate is
\(\gamma_{\LP}\), so the amplitude decays at \(\gamma_{\LP}/2\).
The source \(F_{\rm p}\) includes optical injection and the branch
projection; its squared modulus is proportional to the incident laser
intensity. The pump fixes the optical frequency \(\omega_{\rm p}\)
and the phase of the directly driven state. Its central in-plane wave
vector is \(\bk_{\rm p}\), reducing to zero at normal incidence.
For a finite spot, the pump contains a distribution of wave vectors
centred on \(\bk_{\rm p}\).

We reserve \(F_{\rm p}\) for this coherent source and \(P\) for an
incoherent injection rate. The source and decay in
Equation~\eqref{eq:resonant-scalar-gpe} break particle and energy
conservation; the pump-locked field is a driven polariton fluid rather
than a spontaneously phase-selected condensate
\citep{CarusottoCiuti2004,carusotto2013}.

\subsection{Scalar response and optical bistability}
\label{sec:scalar-bistability}

Interactions can make the stationary response to a coherent laser
multivalued. To find the corresponding densities, take a plane-wave
pump with constant envelope and a homogeneous potential, whose constant
part is absorbed into the detuning. Writing

\[
\Psi(\br,t)=
\psi(\br,t)
\e^{\ii(\bk_{\rm p}\cdot\br-\omega_{\rm p}t)}
\]
makes a pump-locked solution stationary: \(\psi=\psi_{\rm p}\),
with \(n_{\rm p}=|\psi_{\rm p}|^2\). Its phase relative to the
laser is fixed by the driven response, as illustrated in
Figure~\ref{fig:coherently-driven-polariton-fluid}(a).

Substitution into Equation~\eqref{eq:resonant-scalar-gpe} gives
\begin{equation}
F_{\rm p}
=
\left(
\Delta_{\rm p}-g_{\LP}n_{\rm p}+\ii\Gamma
\right)\psi_{\rm p},
\qquad
|F_{\rm p}|^2
=
n_{\rm p}
\left[
\left(\Delta_{\rm p}-g_{\LP}n_{\rm p}\right)^2+\Gamma^2
\right],
\label{eq:scalar-input-output}
\end{equation}
where
\(\Delta_{\rm p}=\hbar\omega_{\rm p}-E_{\LP}(k_{\rm p})\)
is the pump detuning from the bare lower-polariton resonance and
\(\Gamma=\hbar\gamma_{\LP}/2\) is the energy half-linewidth
associated with the linear decay term in the present model.

For repulsive interactions, \(g_{\LP}>0\), increasing the
polariton density shifts the resonance towards higher energies.
When the pump is initially blue-detuned, this shift brings the
resonance closer to the laser frequency and enhances the
stationary response. The resulting feedback can produce several
stationary densities at the same pump intensity.

To determine when this occurs, we differentiate the
input--output relation:
\[
\frac{d|F_{\rm p}|^2}{dn_{\rm p}}
=
(\Delta_{\rm p}-g_{\LP}n_{\rm p})
(\Delta_{\rm p}-3g_{\LP}n_{\rm p})
+\Gamma^2.
\]
The response becomes S-shaped when
\begin{equation}
\Delta_{\rm p}>\sqrt{3}\,\Gamma,
\qquad
g_{\LP}n_{{\rm f},\pm}
=
\frac{2\Delta_{\rm p}\pm
\sqrt{\Delta_{\rm p}^{\,2}-3\Gamma^2}}{3}.
\label{eq:bistability-folds}
\end{equation}
Here \(n_{{\rm f},\pm}\) are the densities at the two
turning points, or folds, of the stationary response,
shown in Figure~\ref{fig:coherently-driven-polariton-fluid}(b).

To identify which solutions can be observed, we test their response to
spatially uniform perturbations. Linearising about \(\psi_{\rm p}\)
with time dependence \(\e^{-\ii\omega t}\) gives
\begin{equation}
\hbar\omega_\pm(0)
=
-\ii\Gamma
\pm
\sqrt{
(\Delta_{\rm p}-g_{\LP}n_{\rm p})
(\Delta_{\rm p}-3g_{\LP}n_{\rm p})
}.
\label{eq:scalar-homogeneous-stability}
\end{equation}
Since a perturbation grows when
\(\operatorname{Im}\omega>0\), the stationary state is
unstable to homogeneous perturbations precisely when
\[
\frac{d|F_{\rm p}|^2}{dn_{\rm p}}<0.
\]
Thus the intermediate, negative-slope branch is unstable,
whereas both outer branches are stable against homogeneous
perturbations away from the folds. In the pump-intensity
interval where the two outer branches coexist, the system
can exhibit hysteresis under a sufficiently slow variation
of the pump intensity.

This is the single-mode bistability shown in
Figure~\ref{fig:coherently-driven-polariton-fluid}(b). Its interaction-induced
origin is supported by measurements in the strong-coupling regime
\citep{baas2004bistability,carusotto2013}. A spatially extended fluid may
also develop nonuniform perturbations, which require the finite-wave-vector
spectrum considered next.

\subsection{Interaction-modified excitation spectrum}
\label{sec:resonant-excitations}

Allowing a perturbation to carry a wave vector tests the spatial stability
of the pump-locked state. Let \(\bq\) be its wave vector relative to
\(\bk_{\rm p}\), and let \(q=|\bq|\). For a parabolic lower branch,
\(\varepsilon_q=\hbar^2q^2/(2m_{\LP})\) and
\(\mathbf v_{\rm p}=\hbar\bk_{\rm p}/m_{\LP}\). The linearised
frequencies relative to the laser are
\begin{equation}
\hbar\omega_{\pm}(\bq)
=\hbar\mathbf v_{\rm p}\!\cdot\!\bq-\ii\Gamma
\pm\sqrt{\left(\frac{\hbar^2q^2}{2m_{\LP}}
-\Delta_{\rm p}+2g_{\LP}n_{\rm p}\right)^2
-\left(g_{\LP}n_{\rm p}\right)^2}.
\label{eq:resonant-bogoliubov-dispersion}
\end{equation}

The stationary density depends on the pump intensity and on
\(\Delta_{\rm p}=\hbar\omega_{\rm p}-E_{\LP}(k_{\rm p})\).
For a parabolic dispersion, finite pump momentum also adds the real
Doppler shift \(\hbar\mathbf v_{\rm p}\cdot\bq\) to the spectrum.
It therefore affects propagation and scattering from a stationary defect
even when its contribution to the stationary density has been absorbed
into the detuning.

The two signs in Equation~\eqref{eq:resonant-bogoliubov-dispersion}
describe the normal and ghost branches arising from particle--hole
mixing. At \(\Delta_{\rm p}=g_{\LP}n_{\rm p}\), the square root takes the
Bogoliubov form
\(\sqrt{\varepsilon_q(\varepsilon_q+2g_{\LP}n_{\rm p})}\).
Its real part is sound-like at small \(q\), apart from the Doppler
shift. The modes remain damped, however, and their frequencies are not
protected by a Goldstone theorem: the coherent pump explicitly fixes
the phase. For other detunings, the square root may be imaginary over a
finite momentum interval. The real parts of the branches then coincide,
but this need not imply an instability: exponential growth requires
\(\operatorname{Im}\omega>0\), not merely a negative radicand.
Figure~\ref{fig:coherently-driven-polariton-fluid}(c) illustrates a
regime in which the real frequencies coincide while both modes decay.
These spectra were predicted in Ref.~\citep{CarusottoCiuti2004}; their
interaction-induced modification has been measured experimentally,
with reservoir-induced energy shifts needed for quantitative modelling
in some conditions \citep{stepanov2019}.

For a normal-incidence pump, the excitation spectrum also provides a
criterion for modulational instability. Define the dimensionless detuning
\(d=\Delta_{\rm p}/\Gamma\) and condensate density
\(x=g_{\LP}n_{\rm p}/\Gamma\). With perturbations proportional to
\(\e^{-\ii\omega t}\), a mode with physical wave number \(q\) grows if
\begin{equation}
\left[\frac{\hbar^2q^2}{2m_{\LP}\Gamma}-d+2x\right]^2<x^2-1.
\label{eq:coherent-dimensionless-stability}
\end{equation}
A state stable against spatially uniform perturbations can therefore
be unstable at finite wave number. For the parameters of
Figure~\ref{fig:coherently-driven-polariton-fluid}(b), this happens on
a narrow segment of the lower branch before its homogeneous fold.
The line styles in that panel classify homogeneous stability only.
Spatial growth can pre-empt the switching predicted by the single-mode
response. The criterion assumes a homogeneous background; for a finite
pump spot, the density and flow are generally nonuniform, and stability
must be tested about that profile with the appropriate boundary conditions.

\subsection{Superfluid response of a coherently driven fluid}
\label{sec:coherent-superfluid-response}

A weak static defect tests the same spectrum through the response of a
flowing fluid. The pump momentum sets
\(\mathbf v_{\rm p}=\hbar\bk_{\rm p}/m_{\LP}\). Elastic scattering
from a defect at rest changes in-plane momentum but not optical frequency.
The resulting field perturbation is stationary in the frame rotating at
the pump frequency, so its linear response is evaluated at \(\omega=0\).
A weakly damped mode close to this frequency gives a large response.

Interactions reshape the available scattering channels. In a suitable
subsonic regime, resonant scattering from the defect and the associated
density wake can be strongly suppressed, as predicted by
Carusotto and Ciuti \citep{CarusottoCiuti2004} and subsequently observed
by Amo et al.~\citep{Amo2009}. At higher flow velocities, the
experiment revealed a Cherenkov-like wake. This suppression of defect
scattering is an experimentally accessible superfluid-like response of
the driven polariton fluid, not a statement that the open system is
free of dissipation.

Finite linewidths, detuning and pump geometry modify the equilibrium
Landau reference \(v<c_s\) \citep{carusotto2013}. Phase locking by the
laser does not preclude suppression of defect scattering: the origin of
coherence and the response to an obstacle are different questions.
So far both have been considered for one polarisation. Restoring the
second component allows the driven fluid to switch its polarisation as
well as its intensity.

\subsection{Spinor extension and polarisation multistability}
\label{sec:polarisation-multistability}

To study polarisation switching, we retain both circular components of
the lower-polariton field. We first restrict to a spatially uniform mode
at normal incidence, \(\bk_{\rm p}=0\), and set
\(\Delta_Z^{(E)}=0\). The TE--TM term vanishes for this pumped mode;
the constant linear anisotropy remains:
\begin{equation}
\ii\hbar\partial_t\Psi_{\pm}
=\left[E_{\LP}(0)-\ii\Gamma
+\alpha_1|\Psi_{\pm}|^2+\alpha_2|\Psi_{\mp}|^2\right]\Psi_{\pm}
+\frac{\delta_{\rm l}}{2}\Psi_{\mp}
+F_{\pm}\e^{-\ii\omega_{\rm p}t}.
\label{eq:resonant-spinor-gpe}
\end{equation}
Here \(\Gamma=\hbar\gamma_{\LP}/2\), and \(\alpha_1\) and
\(\alpha_2\) are the interactions of co-circular and counter-circular
polaritons. The real signed splitting \(\delta_{\rm l}\) produces linear
eigenenergies \(E_{\LP}(0)\pm\delta_{\rm l}/2\), separated by
\(|\delta_{\rm l}|\). Its sign specifies the ordering in the chosen
basis; in Section~\ref{sec:spin-relaxation} we use
\(\delta_{\rm l}=-2\delta\).

At finite \(\bk_{\rm p}\), a plane-wave state acquires the additional
coupling \(\beta_{\rm LT}(k_{{\rm p},x}\mp\ii k_{{\rm p},y})^2\),
which changes its effective linear anisotropy. Spatial perturbations
sample other wave vectors, so a constant replacement cannot describe
their general TE--TM response. This remains true for finite-wave-vector
perturbations of a mode pumped at normal incidence.

For the circular basis
\(\mathbf e_\pm=(\mathbf e_x\pm\ii\mathbf e_y)/\sqrt2\),
put \(n=|\Psi_+|^2+|\Psi_-|^2\). The Stokes components are
\begin{equation}
\begin{aligned}
S_x&=2\operatorname{Re}(\Psi_+^*\Psi_-),&
S_y&=2\operatorname{Im}(\Psi_+^*\Psi_-),\\
S_z&=|\Psi_+|^2-|\Psi_-|^2.
\end{aligned}
\label{eq:spinor-stokes-correspondence}
\end{equation}
For a coherent spinor, \(|\mathbf S|=n\). With calibrated,
spin-independent outcoupling, the measured normalised Stokes vector is
\((s_1,s_2,s_3)=\mathbf S/n\) for \(n>0\), in the convention of
Equation~\eqref{eq:experimental-stokes}.

To see how several polarisation states arise, first neglect the linear
mixing, \(\delta_{\rm l}=0\). With
\(\Psi_\pm=\psi_\pm\e^{-\ii\omega_{\rm p}t}\) and
\(n_\pm=|\psi_\pm|^2\), the stationary equations become
\begin{equation}
|F_\pm|^2=n_\pm\left[
\left(\Delta_{\rm p}-\alpha_1n_\pm-\alpha_2n_\mp\right)^2
+\Gamma^2\right],\qquad
\Delta_{\rm p}=\hbar\omega_{\rm p}-E_{\LP}(0).
\label{eq:spinor-input-output}
\end{equation}

\begin{figure}[t]
    \centering
    \includegraphics[width=1\linewidth]{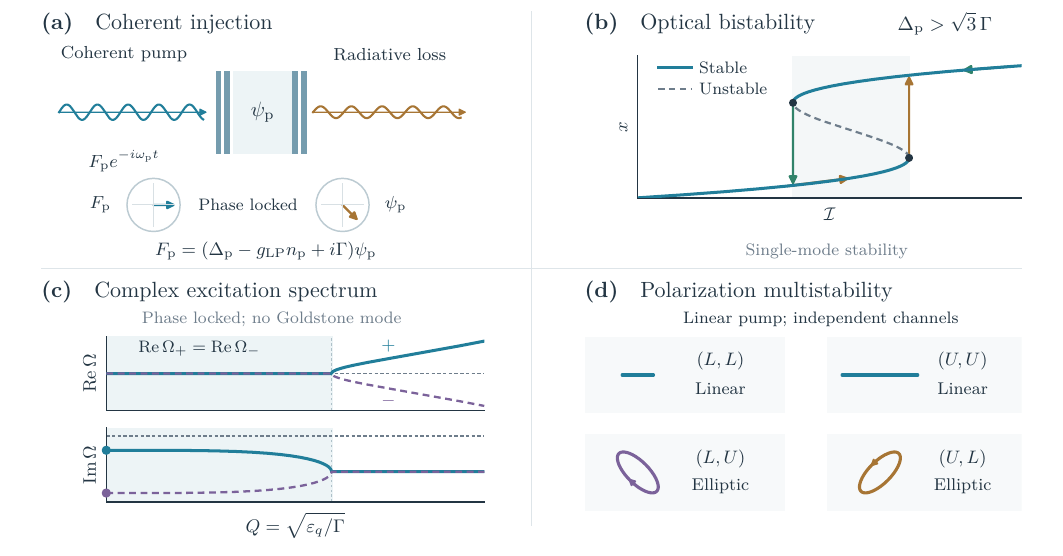}
\caption{Coherently driven--dissipative polariton fluids.
(a) Coherent injection, radiative loss and phase locking.
(b) Optical bistability: line styles show stability (solid) and
instability (dashed) to homogeneous perturbations; arrows indicate pump
scans. The finite-wave-vector instability of part of the lower branch
is described in Section~\ref{sec:resonant-excitations}.
(c) Coincident real frequencies with distinct decay rates: both modes
remain damped, without a Goldstone mode.
(d) Four homogeneous steady states of independent circular
channels under a linearly polarised pump, each stable to
spatially uniform perturbations. The pairs label dimensionless component densities
$x_\pm=\alpha_1n_\pm/\Gamma$, with $L=2-\sqrt{2}$ and
$U=2+\sqrt{2}$. The mixed states $(L,U)$ and $(U,L)$ have
$\rho_{\rm c}=(n_+-n_-)/(n_++n_-)=\mp1/\sqrt{2}$, respectively.
The lines and ellipses trace the real optical electric field over one
period on a common amplitude scale, using
$\mathbf e_\pm=(\mathbf e_x\pm\ii\mathbf e_y)/\sqrt2$
and $\exp(-\ii\omega_{\rm p}t)$; arrows follow increasing optical
phase $\omega_{\rm p}t$.
Normalisations: $d=\Delta_{\rm p}/\Gamma$,
$x=g_{\rm LP}n_{\rm p}/\Gamma$,
$\mathcal I=g_{\rm LP}|F_{\rm p}|^2/\Gamma^3$,
$\Omega=\hbar\omega/\Gamma$, $x_\pm=\alpha_1n_\pm/\Gamma$,
$f_\pm=\sqrt{\alpha_1}F_\pm/\Gamma^{3/2}$.
Here $\Gamma=\hbar\gamma_{\rm LP}/2$ and
$Q=\sqrt{\varepsilon_q/\Gamma}$.
Parameters: (b) $\mathbf k_{\rm p}=0$, $d=3$;
(c) $\mathbf k_{\rm p}=0$, $d=1.2$, $x=0.6$;
(d) $d=3$, $f_+=f_-=2$, $\alpha_2=\delta_{\rm l}=0$.
Dimensionless parameters are chosen for illustration only.}
\label{fig:coherently-driven-polariton-fluid}
\end{figure}

The simplest illustration is obtained by setting
\(\alpha_2=\delta_{\rm l}=0\). The two circular components then form
independent scalar bistable systems. Within their bistability interval,
each component can occupy a lower (\(L\)) or an upper (\(U\)) branch
stable against homogeneous perturbations. A linearly polarised pump drives the circular components with
equal intensities, and the homogeneous equations admit four stable
combinations: \((L,L)\), \((U,U)\), \((L,U)\) and \((U,L)\). Identical
initial responses remain identical under a symmetric deterministic pump
ramp; asymmetric preparation or fluctuations can select a mixed state.
The states $(L,L)$ and $(U,U)$ have the same linear polarisation but different intensities. The mixed states have unequal populations and are elliptically
polarised, with opposite circular-polarisation degrees. Thus the familiar
scalar bistability in Figure~\ref{fig:coherently-driven-polariton-fluid}(b)
already explains the four steady outputs (three distinct polarisations) shown in
Figure~\ref{fig:coherently-driven-polariton-fluid}(d); the parameters
used to draw them are given in the caption.

An opposite-spin interaction couples the two circular responses: the
population of each component shifts the resonance of the other and
therefore changes the switching thresholds and stability. In particular,
a weak attractive opposite-spin interaction can enhance the population
imbalance and produce additional switching regimes under a linearly
polarised pump \citep{gippius2007multistability}. Fixed
linear-polarisation splitting and momentum-dependent TE--TM coupling
further modify this behaviour. The effect of a momentum-independent
splitting in a one-dimensional polariton channel was investigated in Ref.~\citep{bozat2012multistability},
which also included temperature-dependent scattering with acoustic phonons.

The homogeneous equations describe interaction-induced switching but
omit propagation, nonlinear spin-dependent losses and incoherent excitonic
populations. Here a reservoir is a population described by its density
rather than by a field phase-locked to the polaritons. It is called
nonradiative when its direct optical emission is forbidden or weak in the
relevant spectral and momentum range; this is distinct from the absence
of phase locking. Such populations can accumulate even under resonant
pumping and shift the polariton energy. Switching and hysteresis were
observed in confined modes \citep{paraiso2010multistability}, and modelling
ultrafast control of bistable and tristable spin-memory states required
nonlinear losses and nonradiative populations \citep{cerna2013spinmemory}.
Including reservoir dynamics also improved the description of measured
power-dependent switching \citep{wouters2013spinmultistability}. This
reservoir need not directly feed the coherent field. Under non-resonant
pumping, by contrast, reservoir-to-condensate transfer is the feeding
mechanism itself.

\section{Non-resonantly pumped polariton condensates and incoherent reservoirs}
\label{sec:nonresonant-pump}

Under non-resonant optical excitation, the pump creates carriers and
excitons above the occupied polariton modes. Relaxation and stimulated
scattering then supply particles to the condensate without prescribing
its optical phase. Efficient relaxation can produce a near-thermal
distribution, but a stationary state generally reflects the balance of
feeding and decay. That balance also influences the spatial profile and
stability \citep{deng2010,carusotto2013}.

The coherent exciton amplitude in
Equation~\eqref{eq:four-field-exciton-photon} does not specify the
occupations that feed the polariton field. Microscopic and stochastic
theories describe scattering and fluctuations explicitly
\citep{szymanska2007fluctuation,wouters2009stochastic}. Here we retain the
mean-field order parameter and represent the feeding populations by
reservoir densities. This adds particle-transfer dynamics to the
lower-branch description rather than replacing the coherent exciton
amplitude by a reservoir.

\subsection{Two reservoirs and elimination of the inactive population}
\label{sec:reservoir-hierarchy}

The coherent field \(\Psi(\br,t)\) describes lower polaritons near
the branch minimum, with kinetic operator
\(-\hbar^2\nabla^2/(2m_{\LP})\). The higher-energy populations are
described by densities: individual occupations contribute to feeding and
energy shifts without forming a phase-locked field. Bright excitons can
couple to the cavity mode, whereas dark states do not couple directly to
the relevant optical mode. Phonons, exciton collisions and disorder can
redistribute these populations.

To distinguish successive feeding stages, let \(n_A\) denote an active
population that transfers particles directly to the condensate, and
\(n_I\) an inactive population that first supplies \(n_A\). These names
specify transfer pathways, not optical selection rules. The inactive
population can also shift the condensate energy. Two stages are useful
when their response times differ; such models describe, for example,
relaxation oscillations under pulsed pumping \citep{opala2018relaxation}.
We use a linear transfer law to make the two response times explicit:
\begin{subequations}
\label{eq:active-inactive-reservoirs}
\begin{align}
\ii\hbar\partial_t\Psi
&=\left[-\frac{\hbar^2\nabla^2}{2m_{\LP}}+V+g_C|\Psi|^2
+g_A n_A+g_I n_I
+\frac{\ii\hbar}{2}(Rn_A-\gamma_C)\right]\Psi,\\
\partial_t n_A
&=P_A+W_{IA}n_I-(\gamma_A+R|\Psi|^2)n_A+D_A\nabla^2n_A,\\
\partial_t n_I
&=P_I-(\gamma_I+W_{IA})n_I+D_I\nabla^2n_I.
\end{align}
\end{subequations}
The injection rates \(P_A,P_I\) are per unit area;
\(\gamma_C,\gamma_A,\gamma_I\) are population-decay rates.
\(W_{IA}\) transfers particles from \(n_I\) to \(n_A\), and
\(Rn_A\) is the stimulated condensate-feeding rate. The real
coefficients \(g_A,g_I\) give energy shifts, while \(D_A,D_I\)
give reservoir diffusion. Stimulated transfer has opposite signs in the
condensate and active-reservoir density balances. Since the gain multiplies
the field, these equations remain invariant under
\(\Psi\mapsto\e^{\ii\chi}\Psi\). The pump therefore leaves the
condensate phase undetermined. Growth from an exactly empty deterministic
field requires a seed; a stochastic description supplies fluctuations
\citep{wouters2009stochastic}.

The inactive reservoir relaxes at the rate
$A_I=\gamma_I+W_{IA}$. If the pump varies slowly compared with
$A_I^{-1}$ and the characteristic spatial wave numbers satisfy
$D_Ik^2\ll A_I$, its density follows the injection approximately
instantaneously. The corresponding local approximation gives
\begin{equation}
 n_I\simeq\frac{P_I}{A_I},\qquad
 P_{\rm eff}=P_A+\frac{W_{IA}P_I}{A_I},\qquad
 V_{\rm eff}=V+\frac{g_I P_I}{A_I}.
\label{eq:inactive-reservoir-elimination}
\end{equation}
The eliminated population therefore contributes both an effective pump
of the active reservoir and an additional conservative potential.
For a constant uniform pump, this substitution is also valid after the
inactive-reservoir transient has decayed. It is generally invalid during
rapid pump pulses or when diffusion acts on the relevant spatial scale.
The active reservoir remains dynamical after this step.

\subsection{The Wouters--Carusotto model and its stationary states}
\label{sec:wouters-carusotto-model}

\begin{figure}
    \centering
    \includegraphics[width=1\linewidth]{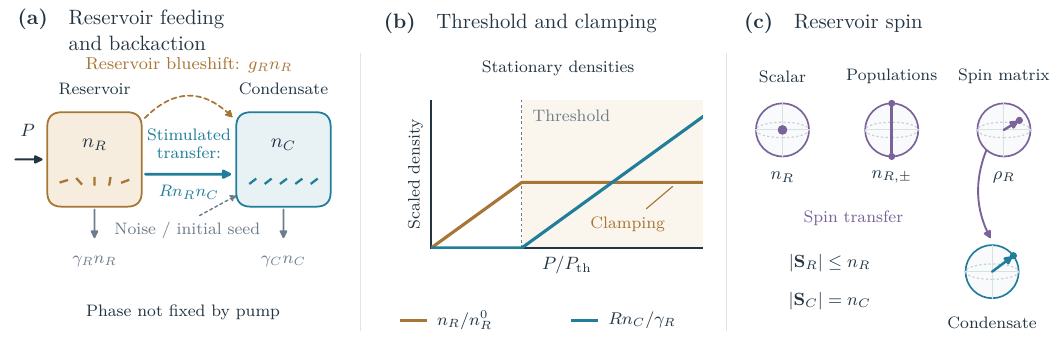}
\caption{Non-resonantly driven condensates and reservoir spin.
(a) Incoherent pumping, stimulated transfer, particle loss and conservative
reservoir-induced energy shifts.
(b) Homogeneous stationary condensate and reservoir densities, on distinct
density scales, illustrating the threshold and reservoir clamping.
Panels (a) and (b) use the linear feeding law $\mathcal R(n_R)=Rn_R$;
the stationary curves do not by themselves determine dynamical stability.
(c) Scalar, two-circular-population and full spin-density-matrix
representations of the reservoir. These are alternative levels of
polarisation resolution, not consecutive stages of relaxation.
The interior of the reservoir Stokes ball represents partially polarised
populations; a coherent condensate spinor lies on its Stokes sphere.
Reservoir polarisation does not require phase coherence with the condensate.}
\label{fig:nonresonant-reservoir}
\end{figure}

We now write the remaining active density as \(n_R\), with parameters
\(\gamma_R,g_R,D_R\), and denote \(P_{\rm eff},V_{\rm eff}\) by
\(P,V\). The inactive population is still represented through these
effective quantities. Replacing \(Rn_R\) by a general stimulated
transfer rate \(\mathcal R(n_R)\) gives the Wouters--Carusotto-type
model \citep{wouters2007,carusotto2013}:
\begin{subequations}
\label{eq:wc-model}
\begin{align}
\ii\hbar\partial_t\Psi
&=\left[-\frac{\hbar^2\nabla^2}{2m_{\LP}}+V+g_C|\Psi|^2+g_Rn_R
+\frac{\ii\hbar}{2}(\mathcal R(n_R)-\gamma_C)\right]\Psi,
\label{eq:wc-condensate}\\
\partial_tn_R
&=P-\gamma_Rn_R-\mathcal R(n_R)|\Psi|^2+D_R\nabla^2n_R.
\label{eq:wc-reservoir}
\end{align}
\end{subequations}
The difference \(\mathcal R(n_R)-\gamma_C\) is the local net feeding rate per condensate particle, and half this difference is the amplitude-growth coefficient.
The real terms \(g_C|\Psi|^2\) and \(g_Rn_R\) describe condensate
and reservoir energy shifts. A single density \(n_R\) averages over
internal reservoir states, but still has its own response time.
Figure~\ref{fig:nonresonant-reservoir}(a) shows these feeding, loss and
energy-shift processes.

To determine the condensation threshold, consider a spatially uniform
pump $P=P_0$ and a constant effective potential $V=V_0$. We absorb $V_0$
into the energy reference and hence write $V=0$ below; frequencies are
measured relative to $[E_{\LP}(0)+V_0]/\hbar$. Assume
$\gamma_C,\gamma_R>0$ and that the increasing function
$\mathcal R(n_R)$ crosses $\gamma_C$ at a unique positive reservoir
density $n_R^0$, with $\mathcal R'(n_R^0)>0$.
For example, these conditions hold for
$\mathcal R(n_R)=Rn_R$ with $R>0$. The noncondensed stationary solution
has $\Psi=0$ and $n_R=P_0/\gamma_R$; a small uniform condensate
perturbation grows at the amplitude rate
\begin{equation}
s_0=\frac12\left[\mathcal R(P_0/\gamma_R)-\gamma_C\right].
\label{eq:wc-trivial-growth-rate}
\end{equation}
Condensation becomes possible when stimulated feeding exceeds the total
polariton population loss. Above threshold, a stationary condensed state
$\Psi=\sqrt{n_C^0}\e^{-\ii\mu t/\hbar}$ satisfies
\begin{equation}
\begin{aligned}
\mathcal R(n_R^0)&=\gamma_C,&
P_{\rm th}&=\gamma_Rn_R^0,\\
n_C^0&=\frac{P_0-P_{\rm th}}{\gamma_C},&
\mu&=g_Cn_C^0+g_Rn_R^0.
\end{aligned}
\label{eq:wc-steady-state}
\end{equation}
Here $n_C^0$ is the stationary condensate density and $\mu$ its
oscillation energy relative to the chosen reference. For the same
scalar polariton mode, $g_C=g_{\LP}$ and
$\gamma_C=\gamma_{\LP}$. The reservoir density is clamped at $n_R^0$
above threshold, while the additional injected particles populate the
condensate. This stationary balance is illustrated in
Figure~\ref{fig:nonresonant-reservoir}(b); the existence of the
solution alone does not establish its stability.

\subsection{Elimination of the active reservoir}
\label{sec:active-reservoir-elimination}

The two-equation model remains necessary when reservoir and condensate
densities evolve on comparable time scales. If the reservoir instead
relaxes much faster than the relevant condensate variations, its density
can be determined approximately from the instantaneous local particle
balance. When reservoir diffusion is neglected, the local balance is
$P\simeq\gamma_R n_R+\mathcal{R}(n_R)|\Psi|^2$.
For the linear feeding law $\mathcal{R}(n_R)=Rn_R$, this gives
\begin{subequations}
\label{eq:reservoir-free-field}
\begin{align}
n_R(\br,t)&\simeq\frac{P(\br,t)}{\gamma_R+Rn(\br,t)},
\qquad n=|\Psi|^2,\label{eq:active-reservoir-elimination}\\
\ii\hbar\partial_t\Psi
&=\left[-\frac{\hbar^2\nabla^2}{2m_{\LP}}+V+g_C n
+\frac{g_RP}{\gamma_R+Rn}
+\frac{\ii\hbar}{2}\left(\frac{RP}{\gamma_R+Rn}-\gamma_C\right)
\right]\Psi.
\label{eq:closed-saturable-gpe}
\end{align}
\end{subequations}
The effective reservoir relaxation rate is $\gamma_R+Rn$.
Elimination requires the relevant time scales of $P$ and $n$ to be
long compared with its inverse. If diffusion is present, the local
approximation also requires $D_Rk^2\ll\gamma_R+Rn$.
The resulting generalised Gross--Pitaevskii equation contains a
saturable gain term and a density-dependent reservoir blueshift, but
no independent dynamical reservoir variable.

For weak saturation, $Rn/\gamma_R\ll1$, the remaining density
dependence can be expanded:
\[
\frac{P}{\gamma_R+Rn}=\frac{P}{\gamma_R}
\left[1-\frac{Rn}{\gamma_R}+O\!\left(\left(\frac{Rn}{\gamma_R}\right)^2\right)\right].
\]
Keeping terms up to cubic order in $\Psi$ gives a complex
Ginzburg--Landau-type equation with a saturating gain and an effective
conservative interaction
$g_C-g_RPR/\gamma_R^2$. This additional expansion is not implied by
fast reservoir relaxation: small saturation, separation of time scales,
and the neglect of diffusion are distinct assumptions
\citep{bobrovska2015adiabatic}.

\subsection{Collective modes and the diffusive phase branch}
\label{sec:wc-collective-modes}

The excitation spectrum tests the time-scale assumption made above.
With a dynamical reservoir, density, phase and reservoir-density
perturbations form a three-mode system. Eliminating the reservoir leaves
two modes. Comparing them will identify the missing reservoir response
and show why density relaxation changes long-wavelength phase motion
from sound propagation to diffusion.

For a uniform condensate above threshold, write
\[
\Psi=\e^{-\ii\mu t/\hbar}
\sqrt{n_C^0+\delta n}\e^{\ii\delta\theta},
\qquad n_R=n_R^0+\delta n_R,
\]
where $\delta n$, $\delta\theta$ and $\delta n_R$ are small
real perturbations. Define the derivative of
the stimulated-scattering rate at the stationary reservoir density and
the effective reservoir relaxation rate by
$\mathcal R'_0=(\dd\mathcal R/\dd n_R)_{n_R^0}>0$ and
$A_R=\gamma_R+n_C^0\mathcal R'_0$, respectively. Linearisation of
Equations~\eqref{eq:wc-model} gives
\begin{subequations}
\label{eq:wc-full-linearisation}
\begin{align}
\partial_t\delta n
&=-\frac{\hbar n_C^0}{m_{\LP}}\nabla^2\delta\theta
+n_C^0\mathcal R'_0\delta n_R,\\
\hbar\partial_t\delta\theta
&=-\left(g_C-\frac{\hbar^2\nabla^2}{4m_{\LP}n_C^0}\right)\delta n
-g_R\delta n_R,\\
\partial_t\delta n_R
&=-\gamma_C\delta n-A_R\delta n_R+D_R\nabla^2\delta n_R.
\end{align}
\end{subequations}
The reservoir density couples to the condensate density through
stimulated scattering and to its phase through the conservative
blueshift. A Fourier perturbation proportional to
$\e^{\ii(\bk\cdot\br-\omega t)}$ satisfies
\begin{equation}
\delta n_R=-\frac{\gamma_C}{A_R+D_Rk^2-\ii\omega}\,\delta n.
\label{eq:wc-frequency-dependent-reservoir}
\end{equation}
Its frequency dependence represents the reservoir delay discarded by
the local-in-time field-only approximation.

If the relevant excitation frequencies obey
$|\omega|\ll A_R+D_Rk^2$ and the spatial response is local,
$D_Rk^2\ll A_R$, the reservoir fluctuation follows the condensate
density approximately instantaneously:
\begin{equation}
\delta n_R\simeq-\frac{\gamma_C}{A_R}\delta n,\qquad
\gamma_{\rm d}=\frac{\gamma_Cn_C^0\mathcal R'_0}{A_R},\qquad
g_{\rm ad}=g_C-\frac{g_R\gamma_C}{A_R}.
\label{eq:wc-adiabatic-reservoir}
\end{equation}
Here $\gamma_{\rm d}>0$ is the relaxation rate of condensate-density
fluctuations in the reduced dynamics, and $g_{\rm ad}$ is the effective
conservative interaction after reservoir adjustment. An increase in the
condensate density depletes the reservoir; for $g_R>0$, the resulting
reduction in the reservoir blueshift weakens the effective repulsion.
Substituting the local response into the first two linearised equations
gives
\begin{equation}
\begin{aligned}
\partial_t\delta n
&=-\frac{\hbar n_C^0}{m_{\LP}}\nabla^2\delta\theta
-\gamma_{\rm d}\delta n,\\
\hbar\partial_t\delta\theta
&=-\left(g_{\rm ad}-\frac{\hbar^2\nabla^2}{4m_{\LP}n_C^0}\right)
\delta n.
\end{aligned}
\label{eq:wc-reduced-linearisation}
\end{equation}
After elimination, the reservoir enters through the density-relaxation
rate \(\gamma_{\rm d}\) and the effective interaction \(g_{\rm ad}\),
rather than as an independent variable. The phase and density modes have
frequencies
\begin{equation}
\hbar\omega_\pm(k)=-\frac{\ii\hbar\gamma_{\rm d}}2
\pm\sqrt{\varepsilon_k(\varepsilon_k+2g_{\rm ad}n_C^0)
-\frac{\hbar^2\gamma_{\rm d}^2}{4}},\qquad
\varepsilon_k=\frac{\hbar^2k^2}{2m_{\LP}}.
\label{eq:wc-diffusive-dispersion}
\end{equation}
They approximate the two slow modes of the full three-mode problem when
the reservoir mode is well separated in decay rate, in particular when
$\gamma_{\rm d}\ll A_R$ near $k=0$. If these conditions fail, the
full frequency-dependent reservoir response must be retained
\citep{wouters2007,bobrovska2015adiabatic}.

At \(k=0\), a uniform phase shift with
\(\delta n=\delta n_R=0\) is an exact zero mode of the full system.
It moves between stationary condensates related by the global symmetry
\(\Psi\mapsto\e^{\ii\chi}\Psi\), giving the mean-field
Nambu--Goldstone mode. In the reduced theory its companion is the
density-relaxation mode, \(\omega_A(0)=-\ii\gamma_{\rm d}\).

For $g_{\rm ad}>0$, let
$c_{\rm ad}^2=g_{\rm ad}n_C^0/m_{\LP}$ denote the squared
long-wavelength sound speed of the corresponding conservative system.
The phase mode instead has the diffusive dispersion
\[
\omega_G(k)=-\ii\frac{c_{\rm ad}^2}{\gamma_{\rm d}}k^2
+O(k^4).
\]
The absence of linear sound propagation at sufficiently small wave
numbers follows from the coupling of phase fluctuations to a relaxing
density. In this reduced model, both real mode frequencies vanish over
a finite interval $0\leq k<k_{\rm flat}$:
\begin{equation}
\begin{aligned}
\operatorname{Re}\omega_\pm(k)&=0\qquad(0\leq k<k_{\rm flat}),\\
k_{\rm flat}&=\frac{\sqrt{2m_{\LP}\varepsilon_*}}{\hbar},\qquad
\varepsilon_*=-g_{\rm ad}n_C^0
+\sqrt{(g_{\rm ad}n_C^0)^2+\hbar^2\gamma_{\rm d}^2/4}.
\end{aligned}
\label{eq:wc-flat-interval}
\end{equation}
The radicand of Equation~\eqref{eq:wc-diffusive-dispersion} is negative
on this interval. The real frequencies coincide, while the two decay
rates remain distinct and momentum dependent. For
\(\hbar\gamma_{\rm d}\ll2g_{\rm ad}n_C^0\), its endpoint is
\(k_{\rm flat}\simeq\gamma_{\rm d}/(2c_{\rm ad})\).
The phase diffusion results from density relaxation and persists when
\(D_R=0\); spatial diffusion of the reservoir is not its cause.
If \(g_{\rm ad}<0\), the long-wavelength phase mode instead grows.

The directly driven field of Section~\ref{sec:resonant-excitations}
can also have coincident real excitation frequencies, but its phase is
fixed explicitly by the laser. A polariton optical parametric oscillator
is different: its coherent pump leaves a relative signal--idler phase
free, which is selected spontaneously above threshold. Claude et al.\
observed the associated diffusive Nambu--Goldstone mode and found that a
phase-fixing beam opens a damping gap
\citep{wouters2007opo,claude2025diffusive}. The shared feature with a
non-resonantly pumped condensate is spontaneous breaking of a continuous
phase symmetry, not identical reservoir dynamics.

\subsection{Applications and range of validity}
\label{sec:wc-applications}

A finite pump spot illustrates why the reservoir cannot always be replaced
by uniform coefficients. The reservoir density provides both a local particle source
and a repulsive potential. Polaritons flow away from the pumped region,
so their profile and spectrum depend on pump geometry, not only on total
power. Coupled field--reservoir simulations describe this dependence
\citep{wouters2008spatial}.

The reservoir response time also matters for stability. In an organic
microcavity, single-shot measurements revealed a dynamical instability
whose description required both the reservoir dynamics and particle currents
induced by the finite pump spot; eliminating
the reservoir would miss the relevant nonadiabatic response
\citep{bobrovska2018instability}.

Pulsed experiments also reveal the role of local reservoir depletion during condensate growth. Stimulated transfer locally depletes the reservoir and
changes the effective potential, a process known as spatial hole burning.
In long-lifetime inorganic microcavities, single-shot images revealed
filamentation and strong shot-to-shot density variations associated with
this transient depletion in photon-like condensates. A stochastic condensate--reservoir model with
phenomenological energy relaxation reproduces these features
\citep{Estrecho2018}. This is growth on an evolving background, rather than a stability test
of a stationary homogeneous condensate. These experiments distinguish
three ingredients of the model: spatial reservoir depletion, a finite
response time and fluctuations between individual realisations.

\subsection{Spatial ordering and supersolid states}
\label{sec:polariton-supersolids}

Transient filaments should be distinguished from a density pattern that persists in a stationary state.
Reservoir-mediated interactions can also favour a spatially modulated
condensate rather than a uniform one. Of particular interest are
supersolid-like states, in which macroscopic phase coherence coexists
with a spatial density pattern whose position or phase is selected
spontaneously. A density modulation alone is not sufficient evidence:
it can also be imposed directly by the pump, boundaries or a patterned
potential. The essential question is whether the coherent fluid develops
additional spatial order beyond what is explicitly imposed by the setup.

Evidence for emerging supersolidity was reported in polariton
condensates formed in photonic-crystal waveguides
\citep{trypogeorgos2025emerging}. In this setting the relevant
multi-mode dispersion and spatial symmetry differ from those of the
simple positive-mass homogeneous model above, but incoherent populations
and nonlinear mode coupling remain central. In a separate study using an optically defined annular trap,
spontaneously selected angular density patterns were observed
and the collective excitation spectrum was calculated
\citep{kozhevin2025supersolidity}. For the photonic-crystal waveguide discussed above, a subsequent
theoretical study found that reservoir-mediated effective attraction
helps stabilise supersolid order involving a polariton branch with
negative curvature along the waveguide \citep{grudinina2026supersolids}.

The uniform-state analysis above does not describe the formation of these
patterns. An annular trap requires its spatial geometry to be retained,
whereas a photonic crystal requires the relevant band structure and
coupled modes. The resulting collective dynamics can involve both the
condensate phase and the position of the spontaneously selected pattern.

\subsection{Spinor models and polarised reservoirs}
\label{sec:spinor-incoherent-reservoir}

The scalar reservoir can shape a density pattern but cannot carry polarisation information.
To follow how an incoherent pump transfers polarisation to the condensate,
we resolve two reservoir populations, \(n_{R,+}\) and \(n_{R,-}\).
Their separate depletion reflects spin-selective feeding of the two circular
components \citep{li2015spin,cilibrizzi2015spinwhirls}. We also allow
spin relaxation between reservoir populations, as in Ref.~\citep{gnusov2020}. Retaining the
same linear anisotropy and TE--TM coupling as before gives
\begin{subequations}
\label{eq:conventional-spinor-reservoir}
\begin{align}
\ii\hbar\partial_t\Psi_\pm
&=\left[H_0+\alpha_1|\Psi_\pm|^2+\alpha_2|\Psi_\mp|^2
\pm\frac{\Delta_Z^{(E)}}2+\widetilde g_Rn_{R,\pm}\right.\nonumber\\
&\hspace{12mm}\left.
+\frac{\ii\hbar}{2}(\widetilde Rn_{R,\pm}-\gamma_C)\right]\Psi_\pm
+\widehat K_\pm\Psi_\mp,\\
\partial_t n_{R,\pm}
&=P_\pm-(\gamma_R+\widetilde R|\Psi_\pm|^2)n_{R,\pm}
-\frac{\gamma_s}{2}(n_{R,\pm}-n_{R,\mp})+D_R\nabla^2n_{R,\pm},\\
\widehat K_\pm
&=\frac{\delta_{\rm l}}2+
\beta_{\rm LT}(\hat k_x\mp\ii\hat k_y)^2,
\qquad \hat k_j=-\ii\partial_j.
\end{align}
\end{subequations}
Here $H_0=-\hbar^2\nabla^2/(2m_{\LP})+V$,
$n_C=|\Psi_+|^2+|\Psi_-|^2$ is the total condensate density, and
$\gamma_s$ is the relaxation rate of the reservoir's circular population
imbalance. The signed Zeeman energy splitting is $\Delta_Z^{(E)}$.
The constant off-diagonal term $\delta_{\rm l}/2$ represents the
sample's linear-polarisation anisotropy. For a plane wave with in-plane
angle $\varphi_{\bk}$, the TE--TM term is
$\beta_{\rm LT}k^2\e^{\mp2\ii\varphi_{\bk}}$: it vanishes for a
uniform $k=0$ mode but affects propagating waves and spin textures
\citep{shelykh2010review,cilibrizzi2015spinwhirls}.

Two reservoir limits clarify the relation to simpler models. In the
diagonal description used here, transverse reservoir spin coherence is
already neglected. With nearly balanced pumping, rapid exchange between
the circular populations gives $n_{R,+}\simeq n_{R,-}\simeq n_R/2$,
representing an unpolarised reservoir within this approximation. A
sufficient regime is $\gamma_s\gg\gamma_R,\widetilde R n_C,|\omega|$
for the relevant condensate variations. Each condensate component then
couples to half of the total reservoir density. To recover the scalar
feeding and blueshift conventions of Equation~\eqref{eq:wc-model},
one must identify
\begin{equation}
R=\frac{\widetilde R}{2},\qquad
g_R=\frac{\widetilde g_R}{2}.
\label{eq:spinor-scalar-reservoir-normalisation}
\end{equation}
The factors of two convert between a single circular population and
the total density \(n_R=n_{R,+}+n_{R,-}\). Balanced pumping alone does
not ensure this reduction: spin equilibration must also overcome
spin-selective depletion.

At the opposite extreme, suppose that direct exchange between the two
circular reservoir populations is negligible, $\gamma_s\simeq0$.
The two reservoir equations then evolve independently apart from their
coupling through the condensate. If diffusion is also negligible and
each reservoir relaxes faster than the corresponding condensate-density
and pump variations, the local densities can be eliminated:
\begin{equation}
n_{R,\pm}\simeq
\frac{P_\pm}{\gamma_R+\widetilde R|\Psi_\pm|^2}
\simeq\frac{P_\pm}{\gamma_R}
\left(1-\frac{\widetilde R|\Psi_\pm|^2}{\gamma_R}\right).
\label{eq:spinor-reservoir-elimination}
\end{equation}
The first approximation requires a separation of time scales with
characteristic reservoir rates
$\gamma_R+\widetilde R|\Psi_\pm|^2$; the second also requires weak
saturation, $\widetilde R|\Psi_\pm|^2\ll\gamma_R$.
The second approximation retains terms up to first order
in the condensate density $|\Psi_\pm|^2$.

For equal, spatially uniform pumps $P_+=P_-=P_s$,
the net gain term in the equation for
$\partial_t\Psi_\pm$ is
$(a-b|\Psi_\pm|^2)\Psi_\pm$, with
\begin{equation}
\begin{aligned}
a&=\frac12\left(\frac{\widetilde RP_s}{\gamma_R}-\gamma_C\right),&
b&=\frac{\widetilde R^2P_s}{2\gamma_R^2},\\
\alpha_{1,\rm eff}
&=\alpha_1-\frac{\widetilde g_R\widetilde RP_s}{\gamma_R^2}.
\end{aligned}
\label{eq:spinor-cubic-coefficients}
\end{equation}
The coefficient $a$ is the unsaturated net amplitude-growth rate,
$b>0$ describes gain saturation, and $\alpha_{1,\rm eff}$ is the
self-interaction renormalised by local reservoir depletion. The
saturation and conservative energy shift originate from the same
eliminated population.

When $\alpha_{1,\rm eff}>0$, introduce an energy unit $E_*$, a density
unit $n_*=E_*/\alpha_{1,\rm eff}$, a length unit
$\ell_*=\hbar/\sqrt{2m_{\LP}E_*}$ and a time unit $\hbar/E_*$.
After setting $\beta_{\rm LT}=0$ and rescaling fields and coordinates,
we obtain the spinor complex Ginzburg--Landau form used by Borgh,
Keeling and Berloff \citep{Borgh2010}:
\begin{equation}
\begin{aligned}
\ii\partial_t\psi_\pm
={}&\left[-\nabla^2+v+|\psi_\pm|^2+(1-u_a)|\psi_\mp|^2
\pm\frac{\Delta_Z}{2}\right.\\
&\left.\hspace{8mm}
+\ii(\alpha_{\rm g}-\sigma_{\rm sat}|\psi_\pm|^2)\right]\psi_\pm
+J\psi_\mp.
\end{aligned}
\label{eq:borgh-spinor-cgle}
\end{equation}
For the independent-reservoir reduction, the dimensionless parameters
are
\begin{equation}
\begin{aligned}
v&=\frac{V+\widetilde g_RP_s/\gamma_R}{E_*},&
1-u_a&=\frac{\alpha_2}{\alpha_{1,\rm eff}},\\
\alpha_{\rm g}&=\frac{\hbar a}{E_*},&
\sigma_{\rm sat}&=\frac{\hbar b n_*}{E_*},\\
J&=\frac{\delta_{\rm l}}{2E_*},&
\Delta_Z&=\frac{\Delta_Z^{(E)}}{E_*}.
\end{aligned}
\label{eq:borgh-parameter-correspondence}
\end{equation}
The off-diagonal coefficient \(J\) is the dimensionless linear coupling;
by itself it gives a polarisation energy separation \(2|J|\) in units
of \(E_*\). With the later conventions
\(\delta_{\rm l}=-2\delta\) and \(\Delta_Z^{(E)}=-\Delta\),
\(J=-\delta/E_*\). These parameter relations describe the stated
fast-reservoir reduction. The same cubic equation can also be used
phenomenologically, with fitted gain and saturation coefficients.

In the homogeneous version of Equation~\eqref{eq:borgh-spinor-cgle},
the condensate can settle into a fixed linear or elliptic polarisation
or undergo periodic polarisation oscillations. These attractors
can coexist over a range of Zeeman splittings.
Spatially varying solutions also exhibit spin excitations, vortices
and polarisation textures \citep{Borgh2010}.
Related effective models describe non-resonant polarisation bistability
\citep{pickup2018nonresonant}.

With a localised pump, repulsive reservoir interactions drive outward
flow. In the spin-whirl experiment, tight focusing introduced a small
ellipticity into the pump. The model used to interpret the
measurements links this ellipticity to unequal circular reservoir
populations. The resulting splitting acts as an out-of-plane
effective magnetic field and drives pseudospin precession near
the pump spot. Outside the spot, the TE--TM splitting governs
the precession of the propagating polaritons. Together, these
two processes account for the observed rotating polarisation
patterns
\citep{cilibrizzi2015spinwhirls}. Other regimes admit a scalar unpolarised
reservoir \citep{xu2017spinor}; fluctuations must be retained when the
build-up, pinning or switching of polarisation varies between individual
realisations \citep{gnusov2020}.

Two circular populations retain only
\(S_{R,z}=n_{R,+}-n_{R,-}\). They cannot distinguish linearly polarised
pumps with equal circular populations but different orientations.
Some of the authors of the present paper extended the existing model to account for the transverse reservoir
pseudospin by expressing stimulated transfer in terms of the full
spin-density matrix
\citep{shelykh2026polarizedreservoirs}.
Figure~\ref{fig:nonresonant-reservoir}(c) compares these choices of
reservoir variables.

Define the condensate, reservoir and pump matrices by
\begin{equation}
\rho_C=\boldsymbol\Psi\boldsymbol\Psi^\dagger
=\tfrac12(n_C\mathbb I+\mathbf S_C\!\cdot\!\boldsymbol\sigma),\quad
\rho_R=\tfrac12(n_R\mathbb I+\mathbf S_R\!\cdot\!\boldsymbol\sigma),\quad
\mathcal P=\tfrac12(P\mathbb I+\mathbf S_P\!\cdot\!\boldsymbol\sigma).
\label{eq:polarised-reservoir-density-matrices}
\end{equation}
Here $\boldsymbol\sigma$ is the vector of Pauli matrices and
$\mathbb I$ is the $2\times2$ identity. Positivity of the reservoir
and pump matrices requires $n_R,P\geq0$,
$|\mathbf S_R|\leq n_R$ and $|\mathbf S_P|\leq P$; for a pure
condensate spinor, $|\mathbf S_C|=n_C$.
The vector $\mathbf S_P$ specifies the polarisation of the
\emph{incoherent} pump, not a phase-locked optical drive of the
condensate. Off-diagonal entries of $\rho_R$ resolve transverse
reservoir pseudospin, which is absent from the circular-population
model.

One extension that retains these degrees of freedom is
\begin{subequations}
\label{eq:covariant-spinor-reservoir-model}
\begin{align}
\ii\hbar\partial_t\boldsymbol\Psi
&=\left[H_C+H_{\rm int}+2g_R\rho_R
-\frac{\ii\hbar\gamma_C}{2}\mathbb I
+\frac{\ii\hbar\widetilde R}{2}\rho_R\right]\boldsymbol\Psi,\\
\partial_t\rho_R
&=\mathcal P-\gamma_R\rho_R+D_R\nabla^2\rho_R
-\frac{\widetilde R}{2}\{\rho_R,\rho_C\}
+\mathcal L_{\rm spin}[\rho_R].
\end{align}
\end{subequations}
Here $H_C$ contains the Hermitian lower-polariton kinetic energy,
external potential and polarisation couplings. The condensate
interaction operator $H_{\rm int}$ is diagonal in the circular basis,
with entries $\alpha_1n_++\alpha_2n_-$ and
$\alpha_1n_-+\alpha_2n_+$, where $n_\pm=|\Psi_\pm|^2$.
The anticommutator is $\{A,B\}=AB+BA$.
The operator $\mathcal L_{\rm spin}$ is taken to generate
trace-preserving, positivity-preserving reservoir spin relaxation.
For example, with $\gamma_{R,s}\geq0$, isotropic spin randomisation has the form
\[
\mathcal L_{\rm spin}[\rho_R]
=-\gamma_{R,s}(\rho_R-n_R\mathbb I/2).
\]
The conservative term $2g_R\rho_R$ is a phenomenological choice;
independent scalar and pseudospin couplings may be used when required.
The matrix-valued stimulated transfer follows the construction of
Ref.~\citep{shelykh2026polarizedreservoirs}. Under a change of
polarisation basis, the fields, density matrices and spin-dependent
operators must all transform together. This covariance is a
consistency requirement and does not imply that the physical system
has full spin-rotation symmetry.

Stimulated transfer shows why the off-diagonal components matter. Its
contribution to the condensate matrix is

\[
\left.\partial_t\rho_C\right|_{\rm st}
=\frac{\widetilde R}{2}\{\rho_R,\rho_C\},
\]
with an opposite contribution to $\partial_t\rho_R$. Thus this
transfer conserves $\rho_C+\rho_R$ when other processes are
omitted. Nevertheless, a diagonal reservoir is not generally
preserved by the evolution:
\begin{equation}
\left.\partial_t(\rho_R)_{+-}\right|_{\rm st,\,(\rho_R)_{+-}=0}
=-\frac{\widetilde Rn_R}{2}\Psi_+\Psi_-^*.
\label{eq:reservoir-transverse-source}
\end{equation}
Selective depletion can therefore generate an in-plane reservoir
pseudospin even from an initially unpolarised population. A purely
diagonal reservoir description requires sufficiently rapid transverse
spin dephasing or a special invariant polarisation configuration. For a spatially uniform condensate with no imposed polarisation
splitting, the presence of a finite threshold in pump ellipticity
separating stationary from precessing condensate polarisation was reported. The
threshold decreases as transverse spin relaxation in the reservoir
becomes faster. In the limit of vanishing transverse relaxation time,
the model reduces to a description with two circular reservoir
populations \citep{shelykh2026polarizedreservoirs}. 

\section{Pure energy relaxation in driven--dissipative polariton condensates}
\label{sec:pure-energy-relaxation}

\subsection{Norm-preserving relaxation in a scalar polariton fluid}
\label{sec:scalar-pure-energy-relaxation}

Feeding and loss control the condensate population, but the fastest-growing
mode need not be the lowest-energy one. An additional relaxation process
can redistribute an occupied field towards lower energies without changing
its total particle number. The minimal reservoir model has no separate
channel of this kind, although its spatial gain, losses and time-dependent
reservoir potential can change the condensate energy.

Dissipative Gross--Pitaevskii terms and stimulated scattering between modes
provide different descriptions of energy redistribution
\citep{Pitaevskii1959,wouters2010energy,wouters2012energy,Solnyshkov2014}.
Here we use the hydrodynamic prescription of Ref.~\citep{Saltykova2025}:
a dissipative term is added to the phase equation while the continuity
equation is left unchanged. We first switch off pumping, loss and the
reservoir so that particle conservation and energy dissipation can be
checked separately.

We retain the convention \(\Psi=\sqrt n\,\e^{\ii\theta}\) used above and
consider a real, time-independent potential \(V(\br)\). The energy and
particle current are
\begin{equation}
\begin{aligned}
E[n,\theta]&=\int\!\dd^2r\,\bigg[
\frac{\hbar^2}{2m_{\LP}}
\left(|\nabla\sqrt n|^2+n|\nabla\theta|^2\right)
+Vn+\frac{g_C}{2}n^2\bigg],\\
\mathbf j&=\frac{\hbar}{m_{\LP}}n\nabla\theta
=\frac{\hbar}{m_{\LP}}\operatorname{Im}(\Psi^*\nabla\Psi).
\end{aligned}
\label{eq:pure-relaxation-energy}
\end{equation}
We assume periodic boundaries or sufficiently rapid decay at infinity so
that the surface terms in both the particle and energy balances vanish.
In regions with \(n>0\), the functional derivatives are
\begin{equation}
\begin{aligned}
\frac{\delta E}{\delta\theta}
&=-\frac{\hbar^2}{m_{\LP}}\nabla\!\cdot(n\nabla\theta)
=-\hbar\nabla\!\cdot\mathbf j,\\
\frac{\delta E}{\delta n}
&=-\frac{\hbar^2}{2m_{\LP}}
\frac{\nabla^2\sqrt n}{\sqrt n}
+\frac{\hbar^2}{2m_{\LP}}|\nabla\theta|^2+V+g_Cn.
\end{aligned}
\label{eq:pure-relaxation-variations}
\end{equation}
Density and phase are canonically conjugate hydrodynamic variables.
Keeping the conservative continuity equation and adding a dissipative
energy-gradient term to the phase evolution gives
\begin{equation}
\begin{aligned}
\partial_t n&=\frac{1}{\hbar}\frac{\delta E}{\delta\theta}
=-\nabla\!\cdot\mathbf j,\\
\partial_t\theta&=-\frac{1}{\hbar}\frac{\delta E}{\delta n}
-\frac{m_{\LP}\lambda}{\hbar^2}\frac{\delta E}{\delta\theta},
\qquad \lambda\geq0.
\end{aligned}
\label{eq:pure-relaxation-canonical}
\end{equation}
The added term is \(+\lambda\nabla\!\cdot(n\nabla\theta)\).
With the two-dimensional density normalisation used here,
\([\lambda]={\rm length}^4/{\rm time}\).
It changes subsequent transport through the phase, without adding a
source to the density equation. The coefficient is a phenomenological
mobility
\citep{Saltykova2025}.

\begin{figure}
    \centering
\includegraphics[width=1\linewidth]{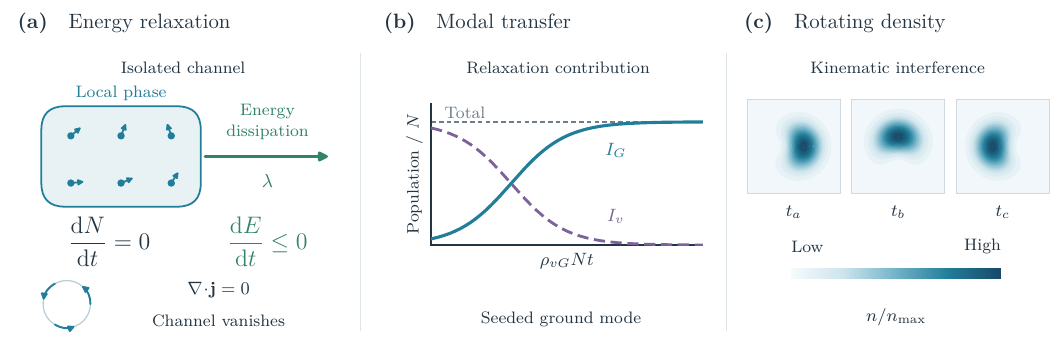}
\caption{Pure energy relaxation and two-mode dynamics.
(a) With static confinement and vanishing boundary fluxes, the isolated model conserves particle number and makes energy non-increasing; divergence-free currents are not directly damped.
(b) Relaxation-only population transfer in the two-mode approximation,
from a higher-energy vortex mode to a weakly seeded ground mode.
The plotted populations are normalised by the conserved sum
\(N=I_G+I_v\).
(c) A separate fixed-population example: harmonic-trap ground--vortex interference produces a rotating density without population oscillations. Snapshots share one maximum-density normalisation and span half a beat period.
The population transfer in (b) requires nonzero occupation of both retained modes.}
\label{fig:pure-energy-relaxation}
\end{figure}

Substituting Equation~\eqref{eq:pure-relaxation-canonical} into
\(\dd E/\dd t=\int[(\delta E/\delta n)\partial_tn+
(\delta E/\delta\theta)\partial_t\theta]\,\dd^2r\)
cancels the Hamiltonian contributions. The remaining particle and
energy balances are
\begin{equation}
\begin{aligned}
N&=\int n\,\dd^2r,\qquad \frac{\dd N}{\dd t}=0,\\
\frac{\dd E}{\dd t}
&=-\frac{m_{\LP}\lambda}{\hbar^2}
\int\!\dd^2r\left(\frac{\delta E}{\delta\theta}\right)^2
=-m_{\LP}\lambda\int\!\dd^2r\,(\nabla\!\cdot\mathbf j)^2\leq0.
\end{aligned}
\label{eq:pure-relaxation-conservation-laws}
\end{equation}
Energy dissipation is controlled by the divergence of the particle
current. For \(\lambda>0\), the total energy decreases whenever
\(\nabla\!\cdot\mathbf j\) is not identically zero, although this channel
neither creates nor removes particles. The distinction between energy
relaxation and particle loss is illustrated in
Figure~\ref{fig:pure-energy-relaxation}(a). For a time-dependent potential,
external work contributes the additional term
\(\int n\,\partial_tV\,\dd^2r\) to the energy balance.

Returning to the complex field gives
\begin{equation}
\begin{aligned}
\ii\hbar\partial_t\Psi
={}&\left[-\frac{\hbar^2\nabla^2}{2m_{\LP}}
+V+g_C|\Psi|^2\right]\Psi+\frac{\ii\hbar\lambda}{2}\Psi
\left(\Psi^*\nabla^2\Psi-\Psi\nabla^2\Psi^*\right).
\end{aligned}
\label{eq:scalar-pure-relaxation-gpe}
\end{equation}
The nonlinear term equals
\(-m_{\LP}\lambda(\nabla\!\cdot\mathbf j)\Psi\).
Its real, state-dependent coefficient acts through the phase and produces
the dissipative balance in
Equation~\eqref{eq:pure-relaxation-conservation-laws}. Written in this
form, the field equation also applies at zeros of \(\Psi\), where the
density--phase coordinates are singular.

The dissipation vanishes for divergence-free currents. In particular,
stationary solutions of the conservative equation, including vortices and
persistent-current states supported by the geometry, remain solutions of
the relaxed equation. Relaxation can nevertheless alter their stability.
The stationary states reached dynamically therefore depend on the initial
state, geometry and stability properties, in addition to the monotonic
energy balance.

\subsection{Elementary excitations}
\label{sec:pure-relaxation-excitations}

The excitation spectrum measures how this channel acts on density and
phase waves. We linearise about the uniform repulsive condensate
\(\Psi_0=\sqrt{n_0}\e^{-\ii g_Cn_0t/\hbar}\), with \(V=0\),
\(g_C>0\) and \(n_0>0\), to compare its sound velocity and damping
with the conservative and reservoir-fed cases. The linearised equations are
\begin{equation}
\begin{aligned}
\partial_t\delta n&=-\frac{\hbar n_0}{m_{\LP}}\nabla^2\delta\theta,\\
\partial_t\delta\theta&=-\frac{g_C}{\hbar}\delta n
+\frac{\hbar}{4m_{\LP}n_0}\nabla^2\delta n
+\lambda n_0\nabla^2\delta\theta.
\end{aligned}
\label{eq:pure-relaxation-linearisation}
\end{equation}
Using \(\e^{\ii(\bq\cdot\br-\omega t)}\), with \(q=|\bq|\), gives
\(\omega^2+\ii\lambda n_0q^2\omega
-c_s^2q^2-\hbar^2q^4/(4m_{\LP}^2)=0\), and hence
\begin{equation}
\begin{aligned}
\omega_\pm(q)&=-\frac{\ii\lambda n_0q^2}{2}
\pm\sqrt{c_s^2q^2+
\left(\frac{\hbar^2}{4m_{\LP}^2}
-\frac{\lambda^2n_0^2}{4}\right)q^4},\\
c_s&=\sqrt{\frac{g_Cn_0}{m_{\LP}}},\qquad
\omega_\pm(q)=\pm c_sq-\frac{\ii\lambda n_0}{2}q^2+O(q^3).
\end{aligned}
\label{eq:pure-relaxation-dispersion}
\end{equation}
At long wavelengths, pure energy relaxation leaves the leading sound
velocity unchanged and adds attenuation proportional to \(n_0q^2\).
The excitations therefore remain propagating as \(q\to0\). This differs
from reservoir-mediated gain, where the condensate density relaxes at a
finite rate and the long-wavelength phase branch can become diffusive.
For \(\lambda n_0>\hbar/m_{\LP}\), the square root becomes imaginary
at sufficiently large momentum, marking a crossover to overdamped modes.
This prediction applies only when those wave numbers remain within the
range of validity of the parabolic lower-polariton description.
For the repulsive homogeneous state at rest, neither branch grows.

Simulations of this model show suppression of short-wavelength wakes,
changes in the stability of flowing states and deceleration of propagating
droplets \citep{Saltykova2025}. Relating these effects to a measured
critical velocity still requires the driven response, including feeding
and decay. We therefore restore the reservoir in the next model.

\subsection{Combining pure energy relaxation with reservoir-mediated gain}
\label{sec:hybrid-relaxation-model}

Adding the phase-relaxation term to the reservoir-fed field lets us compare
its effects on collective modes and on the selected spatial state. This
combination underlies the mode-selection theory of
Ref.~\citep{Saltykova2026ground}. With reservoir diffusion retained as an
additional extension, the equations are

\begin{subequations}
\label{eq:hybrid-reservoir-model}
\begin{align}
\ii\hbar\partial_t\Psi
={}&\left[-\frac{\hbar^2\nabla^2}{2m_{\LP}}+V+g_C|\Psi|^2+g_Rn_R
+\frac{\ii\hbar}{2}(Rn_R-\gamma_C)\right]\Psi
+\mathcal R_\lambda[\Psi],
\label{eq:hybrid-condensate}\\
\partial_t n_R
={}&P(\br)-(\gamma_R+R|\Psi|^2)n_R+D_R\nabla^2n_R,
\label{eq:hybrid-reservoir}\\
\mathcal R_\lambda[\Psi]
={}&\frac{\ii\hbar\lambda}{2}\Psi
\left(\Psi^*\nabla^2\Psi-\Psi\nabla^2\Psi^*\right).
\label{eq:hybrid-pure-term}
\end{align}
\end{subequations}
The additional term leaves the reservoir equation unchanged and gives
\(\dd N/\dd t=\int(Rn_R-\gamma_C)|\Psi|^2\,\dd^2r\).
Thus the complete model is open, even though its \(\lambda\)-dependent
part conserves particle number. Pumping, decay and a time-dependent
reservoir shift also contribute to the energy balance, so the isolated
energy inequality no longer supplies a Lyapunov function for the full
system.

For a uniform condensate at rest, the added term vanishes and the
stationary densities remain those of Equation~\eqref{eq:wc-steady-state}.
Its linearisation adds a phase damping
\(\gamma_\lambda(k)=\lambda n_C^0k^2\), while reservoir adjustment
produces the density damping \(\gamma_{\rm d}\). Using
\(A_R=\gamma_R+Rn_C^0\) and \(g_{\rm ad},\gamma_{\rm d}\) from
Equation~\eqref{eq:wc-adiabatic-reservoir}, the two modes in the local
fast-reservoir limit are

\begin{equation}
\begin{aligned}
\hbar\omega_\pm(k)
={}&-\frac{\ii\hbar}{2}
\bigl[\gamma_{\rm d}+\gamma_\lambda(k)\bigr]\\
&\pm\sqrt{\varepsilon_k(\varepsilon_k+2g_{\rm ad}n_C^0)
-\frac{\hbar^2}{4}\bigl[\gamma_{\rm d}-\gamma_\lambda(k)\bigr]^2}.
\end{aligned}
\label{eq:hybrid-dispersion}
\end{equation}

Equation~(54) assumes a spatially local reservoir response,
$D_R k^2 \ll A_R$, and a fast reservoir for both retained
modes, $|\omega_\pm(k)| \ll A_R$. The stationary coefficients
are evaluated using the full saturable reservoir response. At \(\lambda=0\), this spectrum reduces to
Equation~\eqref{eq:wc-diffusive-dispersion}. For
\(\gamma_{\rm d}>0\), the long-wavelength phase mode becomes
\begin{equation}
\omega_G(k)=-\ii\left(\lambda n_C^0+
\frac{g_{\rm ad}n_C^0}{m_{\LP}\gamma_{\rm d}}\right)k^2+O(k^4).
\label{eq:hybrid-goldstone-limit}
\end{equation}
The effective diffusion coefficient is
\(D_{\rm hyb}=\lambda n_C^0+g_{\rm ad}n_C^0/(m_{\LP}\gamma_{\rm d})\).
Its sign determines long-wavelength damping or growth; at zero, the next
order in momentum is needed. Pure relaxation changes the coefficient
without restoring asymptotic sound propagation while density relaxes at a
finite rate. Equation~(55) assumes a finite density relaxation rate. As $\gamma_d$ tends to zero, the small-$k$ spectrum must be reanalysed. Equation~(54) can be used for this purpose if the local fast-reservoir conditions remain valid.

For the trapped-mode calculation below, we also need a local field equation
with cubic coefficients. This requires a second approximation after
reservoir elimination. With \(D_R=0\), a reservoir that follows the
density gives \(n_R\simeq P/(\gamma_R+Rn)\), where \(n=|\Psi|^2\).
Only when \(Rn\ll\gamma_R\) can this response be expanded as
\begin{equation}
n_R\simeq\frac{P(\br)}{\gamma_R}
\left(1-\frac{Rn}{\gamma_R}\right).
\label{eq:hybrid-weak-saturation}
\end{equation}
Substitution gives
\begin{equation}
\begin{aligned}
\ii\hbar\partial_t\Psi
&=[H_P+g_{\rm eff}n+\ii\hbar(\Gamma_0-\chi n)]\Psi
+\mathcal R_\lambda[\Psi],\\
H_P&=-\frac{\hbar^2\nabla^2}{2m_{\LP}}+V+\frac{g_RP}{\gamma_R},
\qquad g_{\rm eff}=g_C-\frac{g_RRP}{\gamma_R^2},\\
\Gamma_0&=\frac12\left(\frac{RP}{\gamma_R}-\gamma_C\right),
\qquad \chi=\frac{R^2P}{2\gamma_R^2}.
\end{aligned}
\label{eq:hybrid-cubic-field}
\end{equation}
Here \(\Gamma_0\) is the local amplitude-growth rate, \(\chi\) the gain
saturation coefficient and \(g_{\rm eff}\) the interaction corrected by
reservoir depletion. These are the coefficients used in the mode-selection
analysis \citep{Saltykova2026ground}.

The effect of the truncation can be checked already in a uniform stationary
state. For linear feeding above threshold, the full and cubic models give, respectively,
\begin{equation}
\begin{aligned}
n_C^0&=\frac{\gamma_R}{R}
\left(\frac{P_0}{P_{\rm th}}-1\right),\\
n_{C,{\rm cub}}^0&=\frac{\Gamma_0}{\chi}
=\frac{\gamma_R}{R}
\left(1-\frac{P_{\rm th}}{P_0}\right),
\qquad P_{\rm th}=\frac{\gamma_C\gamma_R}{R}.
\end{aligned}
\label{eq:hybrid-stationary-density-comparison}
\end{equation}
The densities agree to leading order in \(P_0/P_{\rm th}-1\).
Near threshold this is consistent with weak saturation; far above threshold,
the full saturable response must be retained. Rapid reservoir response
is required for the time-dependent reduction, but not for the stationary density comparison.

\subsection{Relaxation-induced ground-mode selection}
\label{sec:ground-mode-selection}

Energy relaxation can change the occupied mode as well as the damping
of small perturbations. A structured pump may favour an excited vortex
through its greater overlap with the reservoir
\citep{Eastham2008ModeCompetition,yulin2016spontaneous}, whereas relaxation
transfers population towards lower-energy states. Their competition was
studied in a deep axisymmetric trap with \(P(\br)=P_0\eta(r)\),
\(\eta\geq0\), in Ref.~\citep{Saltykova2026ground}. To isolate this
mechanism, retain the ground mode and one singly charged vortex:

\begin{equation}
\Psi=A_G(t)\phi_G\e^{-\ii\Omega_Gt}
+A_v(t)\phi_v\e^{-\ii\Omega_vt},\qquad
\int\phi_i^*\phi_j\,\dd^2r=\delta_{ij}.
\label{eq:ground-two-mode-expansion}
\end{equation}
The bare-trap eigenmodes satisfy
\([-\hbar^2\nabla^2/(2m_{\LP})+V]\phi_j=\hbar\Omega_j\phi_j\),
with \(\phi_G=y_G(r)\), \(\phi_v=y_v(r)\e^{\ii\varphi}\) and
\(\Omega_G<\Omega_v\). Their profiles are approximately fixed when the
pump-induced and nonlinear shifts are small compared with the relevant
trap-level spacings. Modal growth and population transfer are also taken
to be slow compared with the beating frequency
\(\Delta\Omega=\Omega_v-\Omega_G\).
The local reservoir must follow this beating as well as the slowly
varying populations; a sufficient hierarchy is
\(\Delta\Omega\ll\gamma_R\), together with weak saturation
\(Rn/\gamma_R\ll1\). The reduction retains one vortex handedness and
neglects other spatial modes. Including the pump-induced potential in the
mode basis instead makes its frequencies, profiles and overlap integrals
pump dependent.

With \(I_j=|A_j|^2\), the total population is
\(N\simeq I_G+I_v\). Projecting the cubic field equation and averaging
the rapidly oscillating terms gives
\begin{subequations}
\label{eq:ground-modal-equations}
\begin{align}
\dot I_G&=2I_G\bigl[\Gamma_G-\Sigma_{GG}I_G
-(2\Sigma_{Gv}-\rho_{vG})I_v\bigr],\\
\dot I_v&=2I_v\bigl[\Gamma_v-\Sigma_{vv}I_v
-(2\Sigma_{Gv}+\rho_{vG})I_G\bigr].
\end{align}
\end{subequations}
The coefficients, with the pump amplitude included in \(\Sigma_{ij}\), are
\begin{equation}
\begin{aligned}
\Gamma_j&=\frac12\int\left(\frac{RP}{\gamma_R}-\gamma_C\right)
|\phi_j|^2\,\dd^2r,\\
\Sigma_{ij}&=\frac{R^2}{2\gamma_R^2}
\int P|\phi_i|^2|\phi_j|^2\,\dd^2r,\\
\rho_{vG}&=\lambda\frac{m_{\LP}}{\hbar}(\Omega_v-\Omega_G)
\int|\phi_G|^2|\phi_v|^2\,\dd^2r.
\end{aligned}
\label{eq:ground-modal-coefficients}
\end{equation}
The coefficients \(\Gamma_j\) are amplitude-growth rates, and
\(\Sigma_{ij}\) are pump-weighted saturation coefficients. Coherent
interference produces the factor of two in the cross-saturation terms.
The relaxation coefficient \(\rho_{vG}\) is positive when
\(\lambda>0\) and the modes overlap. Its two contributions are equal
and opposite:

\begin{equation}
\left.\dot I_G\right|_\lambda=+2\rho_{vG}I_GI_v,
\qquad
\left.\dot I_v\right|_\lambda=-2\rho_{vG}I_GI_v.
\label{eq:ground-number-conserving-transfer}
\end{equation}
For \(\Omega_v>\Omega_G\), this transfer increases the ground-mode
population and decreases the vortex population by the same amount. It is
absent at \(\lambda=0\), and for fixed mode profiles its coefficient
depends on their energy separation and overlap rather than directly on
pump strength. Figure~\ref{fig:pure-energy-relaxation}(b) isolates this
process. Both modes must be occupied: an exactly absent mode requires a
seed before it can grow in the deterministic two-mode model.

For \(\Gamma_v>0\), the vortex-only state has
\(I_v=\Gamma_v/\Sigma_{vv}\). A small ground-mode population grows on
this background at the rate \(\Lambda_{G|v}\). Conversely, when
\(\Gamma_G>0\), the ground-only state has
\(I_G=\Gamma_G/\Sigma_{GG}\), and a small vortex population grows at
\(\Lambda_{v|G}\):

\begin{equation}
\begin{aligned}
\Lambda_{G|v}&=2\left[\Gamma_G-
(2\Sigma_{Gv}-\rho_{vG})\frac{\Gamma_v}{\Sigma_{vv}}\right],\\
\Lambda_{v|G}&=2\left[\Gamma_v-
(2\Sigma_{Gv}+\rho_{vG})\frac{\Gamma_G}{\Sigma_{GG}}\right].
\end{aligned}
\label{eq:ground-invasion-rates}
\end{equation}
The ground mode destabilises the vortex-only state when
\(\Lambda_{G|v}>0\), whereas the ground-only state suppresses a vortex
perturbation when \(\Lambda_{v|G}<0\). These are population-growth rates;
the corresponding amplitude-growth rates are smaller by a factor of two.
They locate secondary stability changes rather than the threshold at
which a single-mode branch first appears.

At a coexistence state with both populations positive, the intensity
Jacobian has trace
\(-2(\Sigma_{GG}I_G+\Sigma_{vv}I_v)<0\) and determinant
\(4I_GI_v\Delta_{\rm mix}\). Thus coexistence is stable in the intensity
plane when

\begin{equation}
\Delta_{\rm mix}=
\Sigma_{GG}\Sigma_{vv}-4\Sigma_{Gv}^{\,2}+\rho_{vG}^{\,2}>0.
\label{eq:ground-coexistence-stability}
\end{equation}
The stationary populations are obtained from
\(\Sigma_{GG}I_G+(2\Sigma_{Gv}-\rho_{vG})I_v=\Gamma_G\) and
\((2\Sigma_{Gv}+\rho_{vG})I_G+\Sigma_{vv}I_v=\Gamma_v\);
both must be positive for physical coexistence. These tests classify the
retained populations. Stability against other spatial modes, opposite
vortex handedness and nonadiabatic reservoir fluctuations requires the
corresponding enlarged model.

For the pump and trap considered in Ref.~\citep{Saltykova2026ground},
sufficiently strong pure energy relaxation yields the sequence, with
increasing pump strength, of a vortex condensate, a coherent two-mode
state and finally a ground-mode condensate. The transitions are governed
by the invasion and coexistence conditions above. In the intermediate
state, the two populations are stationary but their interference
produces a rotating density pattern at angular frequency
\(\Omega_v-\Omega_G\), up to mode-dependent reservoir blueshifts and nonlinear corrections. A rotating pattern
thus does not require oscillations of the individual modal populations;
Figure~\ref{fig:pure-energy-relaxation}(c) illustrates this distinction.
Simulations of the reservoir-eliminated field equation reproduce the
sequence, although fixed bare-trap modes become less accurate when the
reservoir-induced potential appreciably alters their profiles.

Adding \(\lambda\) can therefore change the selected state without
changing the pump or particle-loss rates. It does not guarantee ground-mode
selection for every pump geometry or initial condition: modal overlap,
competing states and seeding still matter. Experiments on excited-state
condensation and mode switching provide a broader context
\citep{Maragkou2010Nonground,Sun2018StableSwitching,Urbonas2024Temporal}.

\section{Spin relaxation in polariton condensates}
\label{sec:spin-relaxation}

The scalar channel acts on the common phase. A coherent spinor also has
a relative phase and a population imbalance, so its energy can relax through
reorientation of the polarisation without changing the total population.
Spin-scattering kinetics and coherent-field models describe related spin
processes and textures
\citep{KKavokin2004,shelykh2004,shelykh2006,Kavokin2005OSHE,Leyder2007OSHE}.
We use the hydrodynamic construction of Ref.~\citep{Saltykova2026spin} to
separate internal relaxation from particle loss and to determine the
approach to a stationary polarisation.

\subsection{Hydrodynamic relaxation channels}
\label{sec:spin-hydrodynamic-channels}

\begin{figure}
    \centering
\includegraphics[width=1\linewidth]{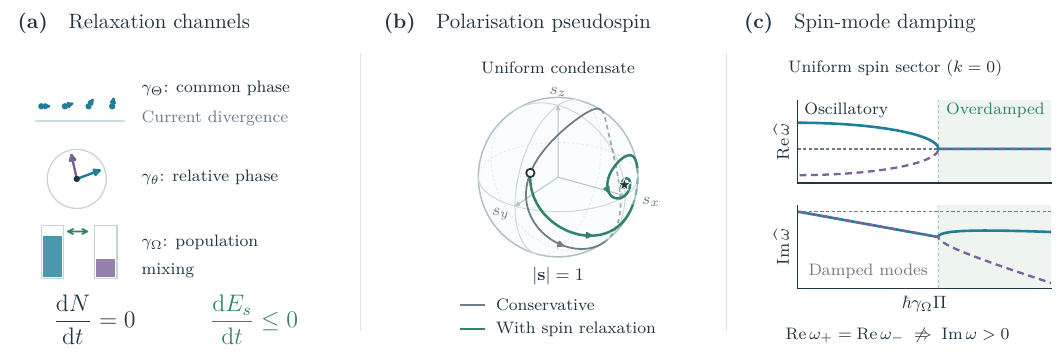}
\caption{Spin relaxation in a coherent polariton condensate.
(a) In the isolated model, three angular mobilities conserve total population and make energy non-increasing for static parameters and vanishing boundary fluxes.
(b) Calculated trajectories of $\mathbf s=\mathbf S/\Pi$ share the initial state (circle); the star marks the energy minimum. Relaxation preserves spin length.
(c) Uniform-spin spectrum at $k=0$:
$\hat\omega=\hbar\omega/(2\delta)$, $\alpha_s=\Delta=0$,
$\Omega_0=\pi/2$, and $\gamma_\theta/\gamma_\Omega=0.2$.
The frequencies follow Equation~\eqref{eq:spin-damped-gap}, with
$\Pi=\Pi_0$. Their real parts coalesce at
$\hbar\gamma_\Omega\Pi=5$. Both spin modes are damped for nonzero
relaxation; this coalescence marks the onset of overdamping, not an
instability.
Dimensionless parameters are chosen for illustration only.}
\label{fig:spin-relaxation}
\end{figure}

To isolate internal relaxation, we again set pumping, radiative loss and
reservoir coupling to zero. We retain a momentum-independent linear
polarisation splitting and a uniform Zeeman field, neglecting the TE--TM
term. The corresponding conservative spinor energy is

\begin{equation}
\begin{aligned}
E_s=\int\!\dd^2r\,\bigg[&
\frac{\hbar^2}{2m_{\LP}}\sum_{j=1,2}|\nabla\Psi_j|^2
+\frac{\alpha_1}{2}(\rho_1^2+\rho_2^2)+\alpha_2\rho_1\rho_2\\
&-\frac{\Delta}{2}(\rho_1-\rho_2)
-\delta(\Psi_1^*\Psi_2+\Psi_2^*\Psi_1)\bigg],
\qquad \rho_j=|\Psi_j|^2.
\end{aligned}
\label{eq:spin-relaxation-energy}
\end{equation}
The indices \(1,2\) denote the \(+, -\) circular components. In this
section \(\Delta\) is the signed Zeeman energy splitting and
\(\delta>0\) is the coherent coupling magnitude. Relative to
Equation~\eqref{eq:general-lower-polariton-spinor}, the conventions are
\(\Delta_Z^{(E)}=-\Delta\) and \(\delta_{\rm l}=-2\delta\);
the linear-polarisation eigenenergies are separated by \(2\delta\) in the single-particle problem at \(\Delta=0\).
All coefficients are spatially uniform and time independent.
Conservative dynamics is generated by
\(\ii\hbar\partial_t\Psi_j=\delta E_s/\delta\Psi_j^*\).

To distinguish relaxation of the total phase from changes in polarisation,
we use the density and phase variables of Ref.~\citep{Saltykova2026spin}:
\begin{equation}
\begin{aligned}
\Psi_{1,2}&=\sqrt{\rho_{1,2}}\,\e^{-\ii\theta_{1,2}},
\qquad \Theta=\frac{\theta_1+\theta_2}{2},\quad
\theta=\theta_1-\theta_2,\\
\Pi&=\rho_1+\rho_2,\qquad
\mathcal Z=\frac{\rho_1-\rho_2}{2}=\frac{\Pi}{2}\cos\Omega.
\end{aligned}
\label{eq:spin-relaxation-coordinates}
\end{equation}
Here \(\Theta\) is the common phase, \(\theta\) the relative phase,
\(\Pi\) the total density and \(\mathcal Z\) half the population
imbalance. The angle \(\Omega\in[0,\pi]\) parameterises that imbalance.
The negative sign in \(\e^{-\ii\theta_j}\) follows the cited spinor
model; relative to the earlier scalar convention, it reverses phase signs,
not the physical current. The canonical momenta conjugate to
\(\Theta,\theta\) are then \(\hbar\Pi,\hbar\mathcal Z\).

Let \(\mathcal E_X=\delta E_s/\delta X\), with the other canonical
variables \((\Pi,\Theta,\mathcal Z,\theta)\) held fixed. As in the
scalar construction, we leave the total-density balance unchanged and add
energy-gradient terms to the three angular motions:
\begin{equation}
\begin{aligned}
\partial_t\Pi&=-\mathcal E_\Theta/\hbar,
&\partial_t\Theta&=\mathcal E_\Pi/\hbar-\gamma_\Theta\mathcal E_\Theta,\\
\partial_t\mathcal Z&=-\mathcal E_\theta/\hbar
-\gamma_\Omega(\Pi^2/4-\mathcal Z^2)\mathcal E_{\mathcal Z},
&\partial_t\theta&=\mathcal E_{\mathcal Z}/\hbar-\gamma_\theta\mathcal E_\theta.
\end{aligned}
\label{eq:spin-relaxation-canonical}
\end{equation}
The nonnegative coefficients
\(\gamma_\Theta,\gamma_\theta,\gamma_\Omega\) are angular mobilities,
with units of area divided by energy and time. Multiplication by the
appropriate energy curvature and density gives the physical relaxation
rates. In particular, the mixing-angle term
\(-\gamma_\Omega\mathcal E_\Omega\) becomes the displayed term in
\(\partial_t\mathcal Z\), since
\(\mathcal E_\Omega=-(\Pi/2)\sin\Omega\,\mathcal E_{\mathcal Z}\).

The total-density equation remains a continuity equation,
\(\partial_t\Pi=-\nabla\!\cdot\mathbf j\), with
\(\mathbf j=-(\hbar/m_{\LP})(\Pi\nabla\Theta+
\mathcal Z\nabla\theta)\). For a fixed, spatially uniform polarisation, the common-phase relaxation
term reduces to the scalar channel when
$\gamma_\Theta=m_{\mathrm{LP}}\lambda/\hbar^2$.

For static parameters and vanishing surface terms, the prescription gives
\begin{equation}
\frac{\dd N}{\dd t}=0,\qquad
\frac{\dd E_s}{\dd t}
=-\int\!\dd^2r\left(
\gamma_\Theta\mathcal E_\Theta^2+
\gamma_\theta\mathcal E_\theta^2+
\gamma_\Omega\mathcal E_\Omega^2\right)\leq0,
\qquad N=\int\Pi\,\dd^2r.
\label{eq:spin-relaxation-dissipation}
\end{equation}
The circular populations can exchange particles while their sum is
conserved. Figure~\ref{fig:spin-relaxation}(a) summarises the three
energy-dissipation channels. The mobilities are phenomenological;
microscopic spin-scattering and energy-transfer calculations are needed
to assign them values for a particular structure.

\subsection{Uniform polarisation and the generalised Landau--Lifshitz equation}
\label{sec:spin-relaxation-uniform}

A uniform state isolates internal relaxation from spatial transport:
\(\Pi\) is constant and the common-phase relaxation term vanishes.
With \(\alpha_s=\alpha_1-\alpha_2\), the two remaining angles obey

\begin{equation}
\begin{aligned}
\dot\theta={}&\frac{\alpha_s\Pi\cos\Omega-\Delta
+2\delta\cot\Omega\cos\theta}{\hbar}
-\gamma_\theta\delta\Pi\sin\Omega\sin\theta,\\
\dot\Omega={}&\frac{2\delta}{\hbar}\sin\theta
+\gamma_\Omega\left[
\frac{\alpha_s\Pi^2}{2}\cos\Omega\sin\Omega
-\frac{\Pi\Delta}{2}\sin\Omega
+\delta\Pi\cos\Omega\cos\theta\right].
\end{aligned}
\label{eq:spin-homogeneous-equations}
\end{equation}
The Stokes vector,
\(\mathbf S=\Pi(\sin\Omega\cos\theta,\sin\Omega\sin\theta,\cos\Omega)\),
has fixed length \(|\mathbf S|=\Pi\), consistently with
Equation~\eqref{eq:spinor-stokes-correspondence}. Its evolution can be
written as precession plus a double-cross-product relaxation term and an
anisotropic correction \citep{Gilbert2004,Saltykova2026spin}:

\begin{equation}
\begin{aligned}
\dot{\mathbf S}&=\mathbf B_{\rm eff}\times\mathbf S
-\lambda_s\mathbf S\times(\mathbf B_{\rm eff}\times\mathbf S)
+\mathbf F_{\rm aniso},\\
\mathbf B_{\rm eff}&=\frac1\hbar(-2\delta,0,\alpha_s S_z-\Delta),
\qquad \lambda_s=\frac{\hbar\gamma_\Omega}{2},\\
\mathbf F_{\rm aniso}&=\delta\left(
\gamma_\theta-\gamma_\Omega\frac{\Pi^2}{S_\perp^2}\right)
\begin{pmatrix} S_y^2\\-S_xS_y\\0\end{pmatrix},
\qquad S_\perp^2=S_x^2+S_y^2.
\end{aligned}
\label{eq:spin-landau-lifshitz}
\end{equation}
The effective magnetic field \(\mathbf B_{\rm eff}\) is in frequency
units, and \(\lambda_s=\hbar\gamma_\Omega/2\) has units of area.
It is distinct from the scalar coefficient \(\lambda\). The term
\(\mathbf F_{\rm aniso}\) retains the independent relative-phase and
mixing-angle mobilities; dropping it would replace the stated model by a
different damping law. All contributions are tangent to the fixed-length
Stokes sphere.

These equations are used for \(\Pi>0\) and \(0<\Omega<\pi\), where
both circular components are nonzero. Constant independent angular
mobilities do not generally define a unique continuous dissipative vector
field at a polarisation pole. Exactly circular initial conditions or
trajectories reaching \(S_\perp=0\) need a regularisation or a globally
defined mobility tensor. The stationary states and linear response below
lie inside the stated domain.

At a fixed-density energy minimum with \(\delta>0\),
\begin{equation}
\theta_0=0,\qquad
\alpha_s\Pi_0\cos\Omega_0-\Delta+2\delta\cot\Omega_0=0,
\qquad
\hbar\dot\Theta=\mu=\frac{\alpha_1+\alpha_2}{2}\Pi_0
-\frac{\delta}{\sin\Omega_0}.
\label{eq:spin-stationary-polarisation}
\end{equation}
The relaxation terms vanish at this stationary state. Relaxation changes the approach
to it, while the stationary orientation follows the same balance of
coupling, Zeeman splitting and interactions as without damping. Two limits
make the balance explicit: the weak-field response near
\(\mathbf S=(\Pi_0,0,0)\) and the predominantly circular state in a
strong positive field,

\begin{equation}
\begin{aligned}
S_z&\simeq\frac{\Pi_0\Delta}{2\delta+\alpha_s\Pi_0},\quad S_y=0
&&(|S_z|\ll\Pi_0),\\
S_x&\simeq\frac{2\delta\Pi_0}{\Delta-\alpha_s\Pi_0},\quad S_y=0
&&(\Delta>0,\ \Delta\gg\delta,|\alpha_s|\Pi_0).
\end{aligned}
\label{eq:spin-stationary-limits}
\end{equation}
The weak-field expression requires positive stiffness
\(2\delta+\alpha_s\Pi_0>0\); a positive \(\alpha_s\) reduces the
circular response. At large positive field, \(S_z\simeq\Pi_0\), and
the transverse component becomes small. The relaxation time depends on
density even when \(\alpha_s=0\), because the angular damping terms
contain \(\Pi\) \citep{Saltykova2026spin}. Representative trajectories
on the Stokes sphere are shown in
Figure~\ref{fig:spin-relaxation}(b).

The weak-field reduction of the circular response is related to
interaction-induced magnetic screening \citep{PLARubo}. Experiments show
magnetic-field-dependent polarisation and spectral anomalies
\citep{Larionov2010,Fischer2014}; in an optical parametric oscillator,
splitting can also be suppressed by nonlinear phase synchronisation
\citep{Walker2011}. Interpreting such measurements therefore requires the
pumping and reservoir dynamics as well as the isolated-spin energy balance.

\subsection{Elementary excitations and the polarisation gap}
\label{sec:spin-relaxation-modes}

Small perturbations distinguish the restoring spin energy from the rate
of polarisation relaxation. We first set the mobilities and Zeeman
splitting to zero and consider the linearly polarised stationary state
\(\theta_0=0\), \(\Omega_0=\pi/2\), with total density \(\Pi_0\).
The density and spin fluctuations of this state decouple. With
\(\varepsilon_k=\hbar^2k^2/(2m_{\LP})\), their dispersions are

\begin{equation}
\begin{aligned}
(\hbar\omega_{\rm d})^2&=\varepsilon_k
[\varepsilon_k+(\alpha_1+\alpha_2)\Pi_0],\\
(\hbar\omega_{\rm s})^2&=(\varepsilon_k+2\delta)
[\varepsilon_k+2\delta+\alpha_s\Pi_0].
\end{aligned}
\label{eq:spin-conservative-branches}
\end{equation}
The stable repulsive case has \(\alpha_1+\alpha_2>0\) and
\(2\delta+\alpha_s\Pi_0>0\). These are the usual density and
polarisation sectors of the spinor spectrum
\citep{Shelykh2007,SolnyshkovDispersion,xu2017spinor}. With both linear and
Zeeman splittings present, the conservative spin gap becomes
\begin{equation}
E_{g,0}^2=2\delta\alpha_s\Pi_0\sin\Omega_0
+\frac{4\delta^2}{\sin^2\Omega_0}.
\label{eq:spin-general-conservative-gap}
\end{equation}
With finite relaxation we use fluctuations proportional to
\(\e^{\ii(\bk\cdot\br-\omega t)}\), so that a negative imaginary
frequency denotes damping. At \(k=0\), linearising the internal-angle
equations at fixed \(\Pi_0\) gives

\begin{equation}
\begin{aligned}
\hbar\omega_{{\rm s},\pm}(0)
&=-\frac{\ii\hbar}{2}(\Gamma_\theta+\Gamma_\Omega)
\pm\sqrt{E_{g,0}^2-
\frac{\hbar^2}{4}(\Gamma_\theta-\Gamma_\Omega)^2},\\
\Gamma_\theta&=\gamma_\theta\delta\Pi_0\sin\Omega_0,\qquad
\Gamma_\Omega=\frac{\gamma_\Omega\Pi_0}{2}
\left(\alpha_s\Pi_0\sin^2\Omega_0+
\frac{2\delta}{\sin\Omega_0}\right).
\end{aligned}
\label{eq:spin-damped-gap}
\end{equation}
Here \(\Gamma_\theta\) and \(\Gamma_\Omega\) are the linear relaxation
rates of the internal angles. At a non-degenerate fixed-density energy
minimum, they are nonnegative and \(E_{g,0}^2>0\). If their difference
makes the radicand negative, the spin modes lose their oscillatory part
but continue to decay. This is the overdamping shown in
Figure~\ref{fig:spin-relaxation}(c), not the onset of an instability.
The common phase supplies a zero-frequency sector; \(\gamma_\Theta\)
enters spatial modes but not the uniform spin gap.

At finite momentum, a tilted stationary spin can couple density and
polarisation fluctuations. Calculated spectra show avoided crossings and
intervals of coincident real frequencies \citep{Saltykova2026spin}; their
stability must be assessed from the imaginary parts as well. In a pumped
system, the internal relaxation terms can be combined with the spin-dependent
particle balances of Section~\ref{sec:spinor-incoherent-reservoir}, keeping
reorientation and particle exchange as separate processes.

\section{Conclusions and outlook}
\label{sec:conclusions}

Particle loss, incoherent feeding and energy relaxation enter the field
equations in different ways. Coherent injection fixes the phase of the
directly driven state and produces a pump-dependent nonlinear response.
Non-resonant feeding leaves the condensate phase free but couples its
density and energy to incoherent populations. A reservoir can be eliminated adiabatically
only when its response is sufficiently fast for the modes being studied;
its effect then remains as saturated gain and a modified interaction.
This time-scale reduction is independent of projecting the coherent fields
onto the lower polariton branch.

The excitation spectra expose the distinction between relaxation channels.
Reservoir-induced density relaxation gives a diffusive long-wavelength
phase mode. In the isolated scalar model, number-conserving relaxation
instead attenuates sound through a term proportional to wave number squared.
Combining the mechanisms changes the phase-diffusion coefficient and can
alter spatial mode selection. For a spinor condensate, relaxation of the relative phase and population
imbalance damps the polarisation dynamics. At $k=0$, the spin modes about a non-degenerate energy minimum
at fixed density become overdamped when
$\hbar|\Gamma_\theta-\Gamma_\Omega|>2E_{g,0}$, where $E_{g,0}$
is the conservative spin gap. Coincident real
frequencies must therefore be interpreted together with decay rates and
the symmetry of the underlying state.

Applying these models quantitatively requires reservoir response times,
spin-dependent couplings and relaxation mobilities to be constrained by
experiment or microscopic calculations. The deterministic equations give
coherent evolution and stability; fluctuations near threshold, long-distance
phase correlations and quantum observables require stochastic or many-body
extensions. Model selection should therefore retain the populations and internal
variables that control the observed dynamics, with faster variables
eliminated only under an explicit separation of time scales.

\section*{Disclosure statement}

No potential conflict of interest was reported by the authors.

\section*{Funding}

A.K.\ was supported by the Icelandic Research Fund (Grant No.~2410550).


\begin{thebibliography}{100}
\newcommand{\printfirst}[2]{#1}
\newcommand{\switchargs}[2]{#2#1}
\providecommand{\url}[1]{\normalfont{#1}}
\providecommand{\urlprefix}{Available at }

\bibitem{carusotto2013}
I. Carusotto and C. Ciuti, \emph{Quantum fluids of light}, Rev. Mod. Phys. 85
  (2013), pp. 299--366.

\bibitem{kavokin2017}
A.V. Kavokin, J.J. Baumberg, G. Malpuech, and F.P. Laussy,
  \emph{Microcavities}, 2nd ed., Oxford University Press, Oxford, 2017.

\bibitem{imamoglu1996}
A. Imamo{\u{g}}lu, R.J. Ram, S. Pau, and Y. Yamamoto, \emph{Nonequilibrium
  condensates and lasers without inversion: Exciton-polariton lasers}, Phys.
  Rev. A 53 (1996), pp. 4250--4253.

\bibitem{deng2010}
H. Deng, H. Haug, and Y. Yamamoto, \emph{Exciton-polariton {Bose}--{Einstein}
  condensation}, Rev. Mod. Phys. 82 (2010), pp. 1489--1537.

\bibitem{kasprzak2006}
J. Kasprzak, M. Richard, S. Kundermann, A. Baas, P. Jeambrun, J.M.J. Keeling,
  F.M. Marchetti, M.H. Szyma{\'n}ska, R. Andr{\'e}, J.L. Staehli, V. Savona,
  P.B. Littlewood, B. Deveaud, and L.S. Dang, \emph{{Bose}--{Einstein}
  condensation of exciton polaritons}, Nature 443 (2006), pp. 409--414.

\bibitem{combescot2008}
M. Combescot, O. Betbeder-Matibet, and F. Dubin, \emph{The many-body physics of
  composite bosons}, Phys. Rep. 463 (2008), pp. 215--320.

\bibitem{savona1999}
V. Savona, \emph{Linear optical properties of semiconductor microcavities with
  embedded quantum wells}, in \emph{Confined Photon Systems}, H. Benisty, J.M.
  G{\'e}rard, R. Houdr{\'e}, J. Rarity, and C. Weisbuch, eds., Lecture Notes in
  Physics Vol. 531, Springer, Berlin,  1999, pp. 173--242.

\bibitem{weisbuch1992}
C. Weisbuch, M. Nishioka, A. Ishikawa, and Y. Arakawa, \emph{Observation of the
  coupled exciton-photon mode splitting in a semiconductor quantum
  microcavity}, Phys. Rev. Lett. 69 (1992), pp. 3314--3317.

\bibitem{hopfield1958}
J.J. Hopfield, \emph{Theory of the contribution of excitons to the complex
  dielectric constant of crystals}, Phys. Rev. 112 (1958), pp. 1555--1567.

\bibitem{shelykh2010review}
I.A. Shelykh, A.V. Kavokin, Y.G. Rubo, T.C.H. Liew, and G. Malpuech,
  \emph{Polariton polarization-sensitive phenomena in planar semiconductor
  microcavities}, Semicond. Sci. Technol. 25 (2010), p. 013001.

\bibitem{deng2003lasing}
H. Deng, G. Weihs, D. Snoke, J. Bloch, and Y. Yamamoto, \emph{Polariton lasing
  vs. photon lasing in a semiconductor microcavity}, Proc. Natl. Acad. Sci. USA
  100 (2003), pp. 15318--15323.

\bibitem{bajoni2007}
D. Bajoni, P. Senellart, A. Lema{\^i}tre, and J. Bloch, \emph{Photon lasing in
  {GaAs} microcavity: Similarities with a polariton condensate}, Phys. Rev. B
  76 (2007), p. 201305.

\bibitem{savvidis2000}
P.G. Savvidis, J.J. Baumberg, R.M. Stevenson, M.S. Skolnick, D.M. Whittaker,
  and J.S. Roberts, \emph{Angle-resonant stimulated polariton amplifier}, Phys.
  Rev. Lett. 84 (2000), pp. 1547--1550.

\bibitem{stevenson2000}
R.M. Stevenson, V.N. Astratov, M.S. Skolnick, D.M. Whittaker, M. Emam-Ismail,
  A.I. Tartakovskii, P.G. Savvidis, J.J. Baumberg, and J.S. Roberts,
  \emph{Continuous wave observation of massive polariton redistribution by
  stimulated scattering in semiconductor microcavities}, Phys. Rev. Lett. 85
  (2000), pp. 3680--3683.

\bibitem{baumberg2000}
J.J. Baumberg, P.G. Savvidis, R.M. Stevenson, A.I. Tartakovskii, M.S. Skolnick,
  D.M. Whittaker, and J.S. Roberts, \emph{Parametric oscillation in a vertical
  microcavity: A polariton condensate or micro-optical parametric oscillation},
  Phys. Rev. B 62 (2000), pp. R16247--R16250.

\bibitem{baas2006}
A. Baas, J.P. Karr, M. Romanelli, A. Bramati, and E. Giacobino, \emph{Quantum
  degeneracy of microcavity polaritons}, Phys. Rev. Lett. 96 (2006), p. 176401.

\bibitem{ciuti2000amplifier}
C. Ciuti, P. Schwendimann, B. Deveaud, and A. Quattropani, \emph{Theory of the
  angle-resonant polariton amplifier}, Phys. Rev. B 62 (2000), p. R4825.

\bibitem{ciuti2001luminescence}
C. Ciuti, P. Schwendimann, and A. Quattropani, \emph{Parametric luminescence of
  microcavity polaritons}, Phys. Rev. B 63 (2001), p. 041303.

\bibitem{whittaker2001parametric}
D.M. Whittaker, \emph{Classical treatment of parametric processes in a
  strong-coupling planar microcavity}, Phys. Rev. B 63 (2001), p. 193305.

\bibitem{carusotto2005coherence}
I. Carusotto and C. Ciuti, \emph{Spontaneous microcavity-polariton coherence
  across the parametric threshold: Quantum {Monte Carlo} studies}, Phys. Rev. B
  72 (2005), p. 125335.

\bibitem{dang1998}
L.S. Dang, D. Heger, R. Andr{\'e}, F. B{\oe}uf, and R. Romestain,
  \emph{Stimulation of polariton photoluminescence in semiconductor
  microcavity}, Phys. Rev. Lett. 81 (1998), pp. 3920--3923.

\bibitem{deng2002}
H. Deng, G. Weihs, C. Santori, J. Bloch, and Y. Yamamoto, \emph{Condensation of
  semiconductor microcavity exciton polaritons}, Science 298 (2002), pp.
  199--202.

\bibitem{richard2005}
M. Richard, J. Kasprzak, R. Andr\'e, R. Romestain, L.S. Dang, G. Malpuech, and
  A. Kavokin, \emph{Experimental evidence for nonequilibrium {Bose}
  condensation of exciton polaritons}, Phys. Rev. B 72 (2005), p. 201301.

\bibitem{richard2005prl}
M. Richard, J. Kasprzak, R. Romestain, R. Andr{\'e}, and L.S. Dang,
  \emph{Spontaneous coherent phase transition of polaritons in {CdTe}
  microcavities}, Phys. Rev. Lett. 94 (2005), p. 187401.

\bibitem{deng2007spatial}
H. Deng, G.S. Solomon, R. Hey, K.H. Ploog, and Y. Yamamoto, \emph{Spatial
  coherence of a polariton condensate}, Phys. Rev. Lett. 99 (2007), p. 126403.

\bibitem{balili2007}
R. Balili, V. Hartwell, D. Snoke, L. Pfeiffer, and K. West,
  \emph{{Bose}--{Einstein} condensation of microcavity polaritons in a trap},
  Science 316 (2007), pp. 1007--1010.

\bibitem{kasprzak2008g2}
J. Kasprzak, M. Richard, A. Baas, B. Deveaud, R. Andr{\'e}, J.P. Poizat, and
  L.S. Dang, \emph{Second-order time correlations within a polariton
  {Bose}--{Einstein} condensate in a {CdTe} microcavity}, Phys. Rev. Lett. 100
  (2008), p. 067402.

\bibitem{keeling2007review}
J. Keeling, F.M. Marchetti, M.H. Szyma{\'n}ska, and P.B. Littlewood,
  \emph{Collective coherence in planar semiconductor microcavities}, Semicond.
  Sci. Technol. 22 (2007), pp. R1--R26.

\bibitem{ballarini2020directional}
D. Ballarini, D. Caputo, G. Dagvadorj, R. Juggins, M. {De Giorgi}, L. Dominici,
  K. West, L.N. Pfeiffer, G. Gigli, M.H. Szyma{\'n}ska, and D. Sanvitto,
  \emph{Directional {Goldstone} waves in polariton condensates close to
  equilibrium}, Nat. Commun. 11 (2020), p. 217.

\bibitem{pieczarka2020observation}
M. Pieczarka, E. Estrecho, M. Boozarjmehr, O. Bleu, M. Steger, K. West, L.N.
  Pfeiffer, D.W. Snoke, J. Levinsen, M.M. Parish, A.G. Truscott, and E.A.
  Ostrovskaya, \emph{Observation of quantum depletion in a non-equilibrium
  exciton--polariton condensate}, Nat. Commun. 11 (2020), p. 429.

\bibitem{pieczarka2022bogoliubov}
M. Pieczarka, O. Bleu, E. Estrecho, M. Wurdack, M. Steger, D.W. Snoke, K. West,
  L.N. Pfeiffer, A.G. Truscott, E.A. Ostrovskaya, J. Levinsen, and M.M. Parish,
  \emph{{Bogoliubov} excitations of a polariton condensate in dynamical
  equilibrium with an incoherent reservoir}, Phys. Rev. B 105 (2022), p.
  224515.

\bibitem{Christopoulos2007}
S. Christopoulos, G.B.H. von  H\"ogersthal, A.J.D. Grundy, P.G. Lagoudakis,
  A.V. Kavokin, J.J. Baumberg, G. Christmann, R. Butt\'e, E. Feltin, J.F.
  Carlin, and N. Grandjean, \emph{Room-temperature polariton lasing in
  semiconductor microcavities}, Phys. Rev. Lett. 98 (2007), p. 126405.

\bibitem{waldherr2018}
M. Waldherr, N. Lundt, M. Klaas, S. Betzold, M. Wurdack, V. Baumann, E.
  Estrecho, A. Nalitov, E. Cherotchenko, H. Cai, E.A. Ostrovskaya, A.V.
  Kavokin, S. Tongay, S. Klembt, S. H{\"o}fling, and C. Schneider,
  \emph{Observation of bosonic condensation in a hybrid monolayer
  {MoSe$_2$}--{GaAs} microcavity}, Nat. Commun. 9 (2018), p. 3286.

\bibitem{zhao2021}
J. Zhao, R. Su, A. Fieramosca, W. Zhao, W. Du, X. Liu, C. Diederichs, D.
  Sanvitto, T.C.H. Liew, and Q. Xiong, \emph{Ultralow threshold polariton
  condensate in a monolayer semiconductor microcavity at room temperature},
  Nano Lett. 21 (2021), pp. 3331--3339.

\bibitem{su2020}
R. Su, S. Ghosh, J. Wang, S. Liu, C. Diederichs, T.C.H. Liew, and Q. Xiong,
  \emph{Observation of exciton polariton condensation in a perovskite lattice
  at room temperature}, Nat. Phys. 16 (2020), pp. 301--306.

\bibitem{zhai2023electrically}
X. Zhai, X. Ma, Y. Gao, C. Xing, M. Gao, H. Dai, X. Wang, A. Pan, S.
  Schumacher, and T. Gao, \emph{Electrically controlling vortices in a neutral
  exciton-polariton condensate at room temperature}, Phys. Rev. Lett. 131
  (2023), p. 136901.

\bibitem{pushkarev2026diode}
A.P. Pushkarev, D. Khmelevskaia, I.A. Matchenya, S.A. Baryshev, D.A. Sannikov,
  A.A. Ekgardt, E.I. Moiseev, N.V. Kryzhanovskaya, A.E. Zhukov, D.V. Krasnikov,
  A.A. Marunchenko, A.V. Yulin, A.G. Nasibulin, and P.G. Lagoudakis,
  \emph{Non-epitaxial perovskite polariton laser diode operating under direct
  current}, Nature 656 (2026), pp. 80--85.

\bibitem{masharin2026dirac}
M. Masharin, I. Chestnov, A. Bochin, P. Kozhevin, V. Shahnazaryan, A. Yulin, I.
  Iorsh, X. Ma, S. Schumacher, S. Makarov, A. Samusev, and A. Nalitov,
  \emph{{Non-Hermitian} trapping of {Dirac} exciton-polariton condensates in a
  perovskite metasurface}, Science Advances 12 (2026), p. eaeg5986.

\bibitem{wang2023crsbr}
T. Wang, D. Zhang, S. Yang, Z. Lin, Q. Chen, J. Yang, Q. Gong, Z. Chen, Y. Ye,
  and W. Liu, \emph{Magnetically-dressed {CrSBr} exciton-polaritons in
  ultrastrong coupling regime}, Nat. Commun. 14 (2023), p. 5966.

\bibitem{li2024crsbr}
Q. Li, X. Xie, A. Alfrey, C.W. Beach, N. McLellan, Y. Lu, J. Hu, W. Liu, N.
  Dhale, B. Lv, L. Zhao, K. Sun, and H. Deng, \emph{Two-dimensional magnetic
  exciton polariton with strongly coupled atomic and photonic anisotropies},
  Phys. Rev. Lett. 133 (2024), p. 266901.

\bibitem{han2025crsbr}
B. Han, H. Shan, K.W. Song, M. Sun, A. Bulavin, I.G. Savenko, M. Esmann, M.
  Struve, V. Solovyeva, L. Lackner, F. Eilenberger, J. Regner, Z. Sofer, O.
  Kyriienko, and C. Schneider, \emph{Exciton-polariton condensate in the van
  der {Waals} magnet {CrSBr}}, arXiv:2501.18233v3 (2025). Preprint, revised 8
  October 2026.

\bibitem{zhang2025crsbr}
H. Zhang, N. Nilforoushan, C. Weidgans, T. Inzenhofer, M. Liebich, J. Riepl, J.
  Hirschmann, I. Gronwald, K. Mosina, Z. Sofer, R. Tyagi, J. Wilhelm, F.
  Mooshammer, F. Dirnberger, and R. Huber, \emph{Magnetic control of an
  exciton--polariton condensate in a van der {Waals} magnet}, Nat. Mater.
  (2026), published online 8 October 2026.

\bibitem{li2026crsbr}
C. Li, C. Shen, X. Ma, K.K. Tang, Y. Zhang, N. Jiang, X. Deng, Q. Wan, J. Song,
  J. Guo, T. Lan, H. Fu, F. Li, Y. Wang, X. Liu, and Q. Zhang,
  \emph{Drastically magnetically tuned coupling strength and nonlinearity in
  {CrSBr} exciton-polaritons}, Light Sci. Appl. 15 (2026), p. 284.

\bibitem{bourzutschky2024raman}
A.N. Bourzutschky, B.L. Lev, and J. Keeling, \emph{Raman-phonon-polariton
  condensation in a transversely pumped cavity}, npj Quantum Materials 9
  (2024), p.~81.

\bibitem{kasprzak2007pol}
J. Kasprzak, R. Andr\'e, L.S. Dang, I.A. Shelykh, A.V. Kavokin, Y.G. Rubo, K.V.
  Kavokin, and G. Malpuech, \emph{Build up and pinning of linear polarization
  in the {Bose} condensates of exciton polaritons}, Phys. Rev. B 75 (2007), p.
  045326.

\bibitem{baumberg2008}
J.J. Baumberg, A.V. Kavokin, S. Christopoulos, A.J.D. Grundy, R. Butt\'e, G.
  Christmann, D.D. Solnyshkov, G. Malpuech, G. Baldassarri H\"oger~von
  H\"ogersthal, E. Feltin, J.F. Carlin, and N. Grandjean, \emph{Spontaneous
  polarization buildup in a room-temperature polariton laser}, Phys. Rev. Lett.
  101 (2008), p. 136409.

\bibitem{ohadi2015}
H. Ohadi, A. Dreismann, Y.G. Rubo, F. Pinsker, Y. del  Valle-Inclan~Redondo,
  S.I. Tsintzos, Z. Hatzopoulos, P.G. Savvidis, and J.J. Baumberg,
  \emph{Spontaneous spin bifurcations and ferromagnetic phase transitions in a
  spinor exciton-polariton condensate}, Phys. Rev. X 5 (2015), p. 031002.

\bibitem{chang2005spinor}
M.S. Chang, Q. Qin, W. Zhang, L. You, and M.S. Chapman, \emph{Coherent spinor
  dynamics in a spin-1 {Bose} condensate}, Nature Physics 1 (2005), pp.
  111--116.

\bibitem{stamperkurn2013spinor}
D.M. Stamper-Kurn and M. Ueda, \emph{Spinor {Bose} gases: Symmetries,
  magnetism, and quantum dynamics}, Reviews of Modern Physics 85 (2013), pp.
  1191--1244.

\bibitem{lagoudakis2008}
K.G. Lagoudakis, M. Wouters, M. Richard, A. Baas, I. Carusotto, R. Andr{\'e},
  L.S. Dang, and B. Deveaud-Pl{\'e}dran, \emph{Quantized vortices in an
  exciton--polariton condensate}, Nat. Phys. 4 (2008), pp. 706--710.

\bibitem{keeling2008vortices}
J. Keeling and N.G. Berloff, \emph{Spontaneous rotating vortex lattices in a
  pumped decaying condensate}, Phys. Rev. Lett. 100 (2008), p. 250401.

\bibitem{penrose1956}
O. Penrose and L. Onsager, \emph{{Bose--Einstein} condensation and liquid
  helium}, Phys. Rev. 104 (1956), pp. 576--584.

\bibitem{gross1961}
E.P. Gross, \emph{Structure of a quantized vortex in boson systems}, Nuovo
  Cimento 20 (1961), pp. 454--477.

\bibitem{pitaevskii1961}
L.P. Pitaevskii, \emph{Vortex lines in an imperfect {Bose} gas}, Sov. Phys.
  JETP 13 (1961), pp. 451--454.

\bibitem{dalfovo1999}
F. Dalfovo, S. Giorgini, L.P. Pitaevskii, and S. Stringari, \emph{Theory of
  {Bose--Einstein} condensation in trapped gases}, Rev. Mod. Phys. 71 (1999),
  pp. 463--512.

\bibitem{PitaevskiiBook}
L.P. Pitaevskii and S. Stringari, \emph{{Bose--Einstein} Condensation},
  International Series of Monographs on Physics Vol. 116, Oxford University
  Press, Oxford, 2003.

\bibitem{bogoliubov1947}
N.N. Bogoliubov, \emph{On the theory of superfluidity}, J. Phys. (USSR) 11
  (1947), pp. 23--32.

\bibitem{andrews1997}
M.R. Andrews, D.M. Kurn, H.J. Miesner, D.S. Durfee, C.G. Townsend, S. Inouye,
  and W. Ketterle, \emph{Propagation of sound in a {Bose--Einstein}
  condensate}, Phys. Rev. Lett. 79 (1997), pp. 553--556.

\bibitem{andrews1998erratum}
M.R. Andrews, D.M. Stamper-Kurn, H.J. Miesner, D.S. Durfee, C.G. Townsend, S.
  Inouye, and W. Ketterle, \emph{Erratum: Propagation of sound in a
  {Bose--Einstein} condensate [{Phys. Rev. Lett.} 79, 553 (1997)]}, Phys. Rev.
  Lett. 80 (1998), p. 2967.

\bibitem{steinhauer2002}
J. Steinhauer, R. Ozeri, N. Katz, and N. Davidson, \emph{Excitation spectrum of
  a {Bose--Einstein} condensate}, Phys. Rev. Lett. 88 (2002), p. 120407.

\bibitem{landau1941}
L. Landau, \emph{Theory of the superfluidity of helium {II}}, Phys. Rev. 60
  (1941), pp. 356--358.

\bibitem{raman1999}
C. Raman, M. K{\"o}hl, R. Onofrio, D.S. Durfee, C.E. Kuklewicz, Z. Hadzibabic,
  and W. Ketterle, \emph{Evidence for a critical velocity in a {Bose--Einstein}
  condensed gas}, Phys. Rev. Lett. 83 (1999), pp. 2502--2505.

\bibitem{matthews1999}
M.R. Matthews, B.P. Anderson, P.C. Haljan, D.S. Hall, C.E. Wieman, and E.A.
  Cornell, \emph{Vortices in a {Bose--Einstein} condensate}, Phys. Rev. Lett.
  83 (1999), pp. 2498--2501.

\bibitem{madison2000}
K.W. Madison, F. Chevy, W. Wohlleben, and J. Dalibard, \emph{Vortex formation
  in a stirred {Bose--Einstein} condensate}, Phys. Rev. Lett. 84 (2000), pp.
  806--809.

\bibitem{yulin2015dark}
A.V. Yulin, D.V. Skryabin, and A.V. Gorbach, \emph{Dark solitons and vortices
  in the intrinsic bistability regime in exciton polariton condensates}, Phys.
  Rev. B 92 (2015), p. 064306.

\bibitem{yulin2022bright}
A.V. Yulin and D.A. Zezyulin, \emph{Bright and dark solitons in the systems
  with strong light-matter coupling: Exact solutions and numerical
  simulations}, Phys. Rev. E 106 (2022), p. 044202.

\bibitem{CarusottoCiuti2004}
I. Carusotto and C. Ciuti, \emph{Probing microcavity polariton superfluidity
  through resonant {Rayleigh} scattering}, Phys. Rev. Lett. 93 (2004), p.
  166401.

\bibitem{baas2004bistability}
A. Baas, J.P. Karr, H. Eleuch, and E. Giacobino, \emph{Optical bistability in
  semiconductor microcavities}, Phys. Rev. A 69 (2004), p. 023809.

\bibitem{stepanov2019}
P. Stepanov, I. Amelio, J.G. Rousset, J. Bloch, A. Lema{\^i}tre, A. Amo, A.
  Minguzzi, I. Carusotto, and M. Richard, \emph{Dispersion relation of the
  collective excitations in a resonantly driven polariton fluid}, Nat. Commun.
  10 (2019), p. 3869.

\bibitem{Amo2009}
A. Amo, J. Lefr{\`e}re, S. Pigeon, C. Adrados, C. Ciuti, I. Carusotto, R.
  Houdr{\'e}, E. Giacobino, and A. Bramati, \emph{Superfluidity of polaritons
  in semiconductor microcavities}, Nat. Phys. 5 (2009), pp. 805--810.

\bibitem{gippius2007multistability}
N.A. Gippius, I.A. Shelykh, D.D. Solnyshkov, S.S. Gavrilov, Y.G. Rubo, A.V.
  Kavokin, S.G. Tikhodeev, and G. Malpuech, \emph{Polarization multistability
  of cavity polaritons}, Phys. Rev. Lett. 98 (2007), p. 236401.

\bibitem{bozat2012multistability}
{\"O}. Bozat, I.G. Savenko, and I.A. Shelykh, \emph{Spin multistability in
  dissipative polariton channels}, Phys. Rev. B 86 (2012), p. 035413.

\bibitem{paraiso2010multistability}
T.K. Para{\"i}so, M. Wouters, Y. L{\'e}ger, F. Morier-Genoud, and B.
  Deveaud-Pl{\'e}dran, \emph{Multistability of a coherent spin ensemble in a
  semiconductor microcavity}, Nat. Mater. 9 (2010), pp. 655--660.

\bibitem{cerna2013spinmemory}
R. Cerna, Y. L{\'e}ger, T.K. Para{\"i}so, M. Wouters, F. Morier-Genoud, M.T.
  Portella-Oberli, and B. Deveaud, \emph{Ultrafast tristable spin memory of a
  coherent polariton gas}, Nat. Commun. 4 (2013), p. 2008.

\bibitem{wouters2013spinmultistability}
M. Wouters, T.K. Para{\"i}so, Y. L{\'e}ger, R. Cerna, F. Morier-Genoud, M.T.
  Portella-Oberli, and B. Deveaud-Pl{\'e}dran, \emph{Influence of a
  nonradiative reservoir on polariton spin multistability}, Phys. Rev. B 87
  (2013), p. 045303.

\bibitem{szymanska2007fluctuation}
M.H. Szyma{\'n}ska, J. Keeling, and P.B. Littlewood, \emph{Mean-field theory
  and fluctuation spectrum of a pumped decaying {Bose--Fermi} system across the
  quantum condensation transition}, Phys. Rev. B 75 (2007), p. 195331.

\bibitem{wouters2009stochastic}
M. Wouters and V. Savona, \emph{Stochastic classical field model for polariton
  condensates}, Phys. Rev. B 79 (2009), p. 165302.

\bibitem{opala2018relaxation}
A. Opala, M. Pieczarka, and M. Matuszewski, \emph{Theory of relaxation
  oscillations in exciton-polariton condensates}, Phys. Rev. B 98 (2018), p.
  195312.

\bibitem{wouters2007}
M. Wouters and I. Carusotto, \emph{Excitations in a nonequilibrium
  {Bose}--{Einstein} condensate of exciton polaritons}, Phys. Rev. Lett. 99
  (2007), p. 140402.

\bibitem{bobrovska2015adiabatic}
N. Bobrovska and M. Matuszewski, \emph{Adiabatic approximation and fluctuations
  in exciton--polariton condensates}, Phys. Rev. B 92 (2015), p. 035311.

\bibitem{wouters2007opo}
M. Wouters and I. Carusotto, \emph{Goldstone mode of optical parametric
  oscillators in planar semiconductor microcavities in the strong-coupling
  regime}, Phys. Rev. A 76 (2007), p. 043807.

\bibitem{claude2025diffusive}
F. Claude, M.J. Jacquet, Q. Glorieux, M. Wouters, E. Giacobino, I. Carusotto,
  and A. Bramati, \emph{Observation of the diffusive {Nambu--Goldstone} mode of
  a non-equilibrium phase transition}, Nat. Phys. 21 (2025), pp. 924--930.

\bibitem{wouters2008spatial}
M. Wouters, I. Carusotto, and C. Ciuti, \emph{Spatial and spectral shape of
  inhomogeneous nonequilibrium exciton--polariton condensates}, Phys. Rev. B 77
  (2008), p. 115340.

\bibitem{bobrovska2018instability}
N. Bobrovska, M. Matuszewski, K.S. Daskalakis, S.A. Maier, and S.
  K{\'e}na-Cohen, \emph{Dynamical instability of a nonequilibrium
  exciton--polariton condensate}, ACS Photonics 5 (2018), pp. 111--118.

\bibitem{Estrecho2018}
E. Estrecho, T. Gao, N. Bobrovska, M.D. Fraser, M. Steger, L. Pfeiffer, K.
  West, T.C.H. Liew, M. Matuszewski, D.W. Snoke, A.G. Truscott, and E.A.
  Ostrovskaya, \emph{Single-shot condensation of exciton polaritons and the
  hole burning effect}, Nat. Commun. 9 (2018), p. 2944.

\bibitem{trypogeorgos2025emerging}
D. Trypogeorgos, A. Gianfrate, M. Landini, D. Nigro, D. Gerace, I. Carusotto,
  F. Riminucci, K.W. Baldwin, L.N. Pfeiffer, G.I. Martone, M. {De Giorgi}, D.
  Ballarini, and D. Sanvitto, \emph{Emerging supersolidity in photonic-crystal
  polariton condensates}, Nature 639 (2025), pp. 337--341.

\bibitem{kozhevin2025supersolidity}
P.N. Kozhevin, A.D. Liubomirov, R.V. Cherbunin, M.A. Chukeev, I.Y. Chestnov,
  A.V. Kavokin, and A.V. Nalitov, \emph{Supersolidity in optically trapped
  polariton condensates}, arXiv:2507.14585 (2025).

\bibitem{grudinina2026supersolids}
A. Grudinina, J. Cao, A. Kavokin, N. Voronova, and A. Nalitov, \emph{Collective
  excitations and stability of nonequilibrium polariton supersolids},
  arXiv:2604.21353 (2026).

\bibitem{li2015spin}
G. Li, T.C.H. Liew, O.A. Egorov, and E.A. Ostrovskaya, \emph{Incoherent
  excitation and switching of spin states in exciton--polariton condensates},
  Phys. Rev. B 92 (2015), p. 064304.

\bibitem{cilibrizzi2015spinwhirls}
P. Cilibrizzi, H. Sigurdsson, T.C.H. Liew, H. Ohadi, S. Wilkinson, A.
  Askitopoulos, I.A. Shelykh, and P.G. Lagoudakis, \emph{Polariton spin
  whirls}, Phys. Rev. B 92 (2015), p. 155308.

\bibitem{gnusov2020}
I. Gnusov, H. Sigurdsson, S. Baryshev, T. Ermatov, A. Askitopoulos, and P.G.
  Lagoudakis, \emph{Optical orientation, polarization pinning, and
  depolarization dynamics in optically confined polariton condensates}, Phys.
  Rev. B 102 (2020), p. 125419.

\bibitem{Borgh2010}
M.O. Borgh, J. Keeling, and N.G. Berloff, \emph{Spatial pattern formation and
  polarization dynamics of a nonequilibrium spinor polariton condensate}, Phys.
  Rev. B 81 (2010), p. 235302.

\bibitem{pickup2018nonresonant}
L. Pickup, K. Kalinin, A. Askitopoulos, Z. Hatzopoulos, P.G. Savvidis, N.G.
  Berloff, and P.G. Lagoudakis, \emph{Optical bistability under nonresonant
  excitation in spinor polariton condensates}, Phys. Rev. Lett. 120 (2018), p.
  225301.

\bibitem{xu2017spinor}
X. Xu, Y. Hu, Z. Zhang, and Z. Liang, \emph{Spinor polariton condensates under
  nonresonant pumping: Steady states and elementary excitations}, Phys. Rev. B
  96 (2017), p. 144511.

\bibitem{shelykh2026polarizedreservoirs}
I.A. Shelykh and A.V. Yulin, \emph{Polarized reservoirs in dynamics of
  polariton condensation}, arXiv:2606.04808 (2026). Preprint.

\bibitem{Pitaevskii1959}
L.P. Pitaevskii, \emph{Phenomenological theory of superfluidity near the lambda
  point}, Sov. Phys. JETP 8 (1959), p. 282, russian original: Zh. Eksp. Teor.
  Fiz. 35, 408 (1958).

\bibitem{wouters2010energy}
M. Wouters, T.C.H. Liew, and V. Savona, \emph{Energy relaxation in
  one-dimensional polariton condensates}, Phys. Rev. B 82 (2010), p. 245315.

\bibitem{wouters2012energy}
M. Wouters, \emph{Energy relaxation in the mean-field description of polariton
  condensates}, New J. Phys. 14 (2012), p. 075020.

\bibitem{Solnyshkov2014}
D.D. Solnyshkov, H. Ter\ifmmode~\mbox{\c{c}}\else  \c{c}\fi{}as, K. Dini, and
  G. Malpuech, \emph{Hybrid {Boltzmann}--{Gross}-{Pitaevskii} theory of
  {Bose}-{Einstein} condensation and superfluidity in open driven-dissipative
  systems}, Phys. Rev. A 89 (2014), p. 033626.

\bibitem{Saltykova2025}
D.A. Saltykova, A.V. Yulin, and I.A. Shelykh, \emph{Quantum hydrodynamics of a
  polariton fluid: Pure energy relaxation terms}, Phys. Rev. B 112 (2025), p.
  L060506.

\bibitem{Saltykova2026ground}
D.A. Saltykova, A.V. Yulin, and I.A. Shelykh, \emph{Ground-state selection by
  pure energy relaxation in polariton condensates}, Phys. Rev. B 114 (2026), p.
  L111303.

\bibitem{Eastham2008ModeCompetition}
P.R. Eastham, \emph{Mode locking and mode competition in a nonequilibrium
  solid-state condensate}, Phys. Rev. B 78 (2008), p. 035319.

\bibitem{yulin2016spontaneous}
A.V. Yulin, A.S. Desyatnikov, and E.A. Ostrovskaya, \emph{Spontaneous formation
  and synchronization of vortex modes in optically induced traps for
  exciton-polariton condensates}, Phys. Rev. B 94 (2016), p. 134310.

\bibitem{Maragkou2010Nonground}
M. Maragkou, A.J.D. Grundy, E. Wertz, A. Lema{\^i}tre, I. Sagnes, P. Senellart,
  J. Bloch, and P.G. Lagoudakis, \emph{Spontaneous nonground state polariton
  condensation in pillar microcavities}, Phys. Rev. B 81 (2010), p. 081307.

\bibitem{Sun2018StableSwitching}
Y. Sun, Y. Yoon, S. Khan, L. Ge, M. Steger, L.N. Pfeiffer, K. West, H.E.
  T{\"u}reci, D.W. Snoke, and K.A. Nelson, \emph{Stable switching among
  high-order modes in polariton condensates}, Phys. Rev. B 97 (2018), p.
  045303.

\bibitem{Urbonas2024Temporal}
D. Urbonas, A.J. Moilanen, K.B. Arnard{\'o}ttir, U. Scherf, R.F. Mahrt, P.
  T{\"o}rm{\"a}, and T. St{\"o}ferle, \emph{Temporal mode switching during
  polariton condensation}, Commun. Phys. 7 (2024), p. 203.

\bibitem{KKavokin2004}
K.V. Kavokin, I.A. Shelykh, A.V. Kavokin, G. Malpuech, and P. Bigenwald,
  \emph{Quantum theory of spin dynamics of exciton-polaritons in
  microcavities}, Phys. Rev. Lett. 92 (2004), p. 017401.

\bibitem{shelykh2004}
I. Shelykh, G. Malpuech, K.V. Kavokin, A.V. Kavokin, and P. Bigenwald,
  \emph{Spin dynamics of interacting exciton polaritons in microcavities},
  Phys. Rev. B 70 (2004), p. 115301.

\bibitem{shelykh2006}
I.A. Shelykh, Y.G. Rubo, G. Malpuech, D.D. Solnyshkov, and A. Kavokin,
  \emph{Polarization and propagation of polariton condensates}, Phys. Rev.
  Lett. 97 (2006), p. 066402.

\bibitem{Kavokin2005OSHE}
A. Kavokin, G. Malpuech, and M. Glazov, \emph{Optical spin {Hall} effect},
  Phys. Rev. Lett. 95 (2005), p. 136601.

\bibitem{Leyder2007OSHE}
C. Leyder, M. Romanelli, J.P. Karr, E. Giacobino, T.C.H. Liew, M.M. Glazov,
  A.V. Kavokin, G. Malpuech, and A. Bramati, \emph{Observation of the optical
  spin {Hall} effect}, Nat. Phys. 3 (2007), pp. 628--631.

\bibitem{Saltykova2026spin}
D.A. Saltykova, A.V. Yulin, and I.A. Shelykh, \emph{Spin relaxation in a
  polariton fluid: Quantum hydrodynamic approach}, Phys. Rev. B 113 (2026), p.
  134513.

\bibitem{Gilbert2004}
T.L. Gilbert, \emph{A phenomenological theory of damping in ferromagnetic
  materials}, IEEE Trans. Magn. 40 (2004), pp. 3443--3449.

\bibitem{PLARubo}
Y.G. Rubo, A.V. Kavokin, and I.A. Shelykh, \emph{Suppression of superfluidity
  of exciton-polaritons by magnetic field}, Phys. Lett. A 358 (2006), pp.
  227--230.

\bibitem{Larionov2010}
A.V. Larionov, V.D. Kulakovskii, S. H\"ofling, C. Schneider, L. Worschech, and
  A. Forchel, \emph{Polarized nonequilibrium {Bose}-{Einstein} condensates of
  spinor exciton polaritons in a magnetic field}, Phys. Rev. Lett. 105 (2010),
  p. 256401.

\bibitem{Fischer2014}
J. Fischer, S. Brodbeck, A.V. Chernenko, I. Lederer, A. Rahimi-Iman, M. Amthor,
  V.D. Kulakovskii, L. Worschech, M. Kamp, M. Durnev, C. Schneider, A.V.
  Kavokin, and S. H\"ofling, \emph{Anomalies of a nonequilibrium spinor
  polariton condensate in a magnetic field}, Phys. Rev. Lett. 112 (2014), p.
  093902.

\bibitem{Walker2011}
P. Walker, T.C.H. Liew, D. Sarkar, M. Durska, A.P.D. Love, M.S. Skolnick, J.S.
  Roberts, I.A. Shelykh, A.V. Kavokin, and D.N. Krizhanovskii,
  \emph{Suppression of {Zeeman} splitting of the energy levels of
  exciton-polariton condensates in semiconductor microcavities in an external
  magnetic field}, Phys. Rev. Lett. 106 (2011), p. 257401.

\bibitem{Shelykh2007}
I. Shelykh, Y. Rubo, and A. Kavokin, \emph{Renormalized dispersion of
  elementary excitations in spinor polariton condensates}, Superlattices
  Microstruct. 41 (2007), pp. 313--320.

\bibitem{SolnyshkovDispersion}
D.D. Solnyshkov, I.A. Shelykh, N.A. Gippius, A.V. Kavokin, and G. Malpuech,
  \emph{Dispersion of interacting spinor cavity polaritons out of thermal
  equilibrium}, Phys. Rev. B 77 (2008), p. 045314.

\end{thebibliography}
\end{document}